%% file: main.tex
\documentclass[sigconf,nonacm]{acmart}

\setcopyright{none}
\input{customs}

\begin{document}

\title[\protocolnamelong]{\protocolnamelong: \texorpdfstring{\\}{} High Speed Continuous Key Agreement}

\author{Yi-Min Lin}
\affiliation{%
    \institution{ETH Zurich}
    \city{Zurich}
    \country{Switzerland}
}

\author{Felix Linker}
\affiliation{%
    \institution{ETH Zurich}
    \city{Zurich}
    \country{Switzerland}
}

\author{Seungju Lee}
\affiliation{%
    \institution{Princeton University}
    \city{Princeton}
    \country{USA}
}

\author{Fran\c{c}ois Wirz}
\affiliation{%
    \institution{ETH Zurich}
    \city{Zurich}
    \country{Switzerland}
}

\author{Long-Hin Fung}
\affiliation{%
    \institution{National Taiwan University}
    \city{Taipei}
    \country{Taiwan}
}

\author{Hsu-Chun Hsiao}
\affiliation{%
    \institution{National Taiwan University}
    \city{Taipei}
    \country{Taiwan}
}

\author{Prateek Mittal}
\affiliation{%
    \institution{Princeton University}
    \city{Princeton}
    \country{USA}
}

\author{Adrian Perrig}
\affiliation{%
    \institution{ETH Zurich}
    \city{Zurich}
    \country{Switzerland}
}

\renewcommand{\shortauthors}{Lin et al.}

\date{}


\input{abstract}

\maketitle

\input{sections/introduction}

\input{sections/related_work}
\input{sections/problem_definition}

\input{sections/overview}

\input{sections/protocol}

\input{sections/formal-verification}

\input{sections/evaluation}
\input{sections/discussion}

\input{sections/conclusion}



\bibliographystyle{ACM-Reference-Format}
\bibliography{reference}



\end{document}

%% file: customs.tex
\usepackage[
    operators,sets,advantage,adversary,primitives,
    complexity,oracles,landau,probability,logic,
    lambda,keys,notions,asymptotics
]{cryptocode}

\usepackage{amsmath,amsfonts}
\makeatletter
\@ifclassloaded{acmart}{%
}{\usepackage{amssymb}}
\makeatother
\usepackage{amsthm}
\usepackage{mathtools}
\usepackage{algorithm}
\usepackage{algpseudocode}
\usepackage{graphicx}
\usepackage{textcomp}
\usepackage{xcolor}
\usepackage{comment}
\usepackage{xspace}
\usepackage{subcaption}
\usepackage{multicol}
\usepackage{tabularx}
\usepackage[capitalise]{cleveref}
\usepackage{listings}
\usepackage{threeparttable}
\usepackage{pifont}
\usepackage{booktabs}
\usepackage[inline]{enumitem}
\usepackage{xurl}
\usepackage{bytefield}
\usepackage{tikz}

\usetikzlibrary{
    arrows.meta,
    positioning,
    calc,
    shapes.geometric,
    backgrounds,
    shadows,
    shapes.symbols,
    decorations,
    patterns,
    decorations.pathreplacing,
    intersections
}

\algloop{FOR}

\definecolor{streamA}{RGB}{192,57,43}   
\definecolor{streamB}{RGB}{41,128,185}  

\definecolor{procColor}{RGB}{245,245,245}
\definecolor{historyBg}{RGB}{255,245,230}
\colorlet{ledgerBg}{historyBg}          

\definecolor{chainColor}{RGB}{41,128,185}
\definecolor{keyColor}{RGB}{39,174,96}
\definecolor{pathColor}{RGB}{149,165,166}

\def\BibTeX{{\rm B\kern-.05em{\sc i\kern-.025em b}\kern-.08em
    T\kern-.1667em\lower.7ex\hbox{E}\kern-.125emX}}

\newif\ifcomments
\commentstrue

\newcommand{\yimin}[1]{\ifcomments\textcolor{red}{[YL: #1]}\fi}

\newcommand{\protocolname}{OMIA\xspace}
\newcommand{\protocolnamelong}{One Miss Is All You Need\xspace}

\newcommand{\omia}{\mathsf{OMIA}}

\newcommand{\ltackamath}{\mathsf{OMIA}}

\newcommand{\role}{\mathsf{role}}

\newcommand{\kdf}{\mathsf{KDF}}

\newcommand{\init}{\mathsf{Init}}
\newcommand{\send}{\mathsf{Send}}
\newcommand{\receive}{\mathsf{Recv}}

\newcommand{\updateEncKey}{\mathsf{UpdSendKey}}
\newcommand{\updateDecKey}{\mathsf{UpdRecvKey}}

\newcommand{\localKey}{k}
\newcommand{\peerKey}{\bar{k}}

\newcommand{\localEpoch}{e}
\newcommand{\peerEpoch}{\bar{e}}

\newcommand{\peerKeys}{\bar{\mathcal{K}}}

\newcommand{\recvHistory}{\bar{H}}

\newcommand{\recvOffset}{\bar{o}}

\newcommand{\pendingSecrets}{\mathcal{S}}

\newcommand{\sessionId}{\sigma}

\newcommand{\updateIdField}{\mathsf{uid}}
\newcommand{\keyId}{\mathsf{kid}}

\newcommand{\skipp}{\mathsf{skip}}

\newcommand{\pid}{\updateIdField}

\newcommand{\encKey}{\localKey}
\newcommand{\decKey}{\peerKey}

\newcommand{\encKeyId}{\localEpoch}
\newcommand{\decKeyId}{\peerEpoch}

\newcommand{\decKeyMap}{\peerKeys}

\newcommand{\decKeyLedger}{\recvHistory}

\newcommand{\skipN}{\recvOffset}

\newcommand{\nonceDict}{\pendingSecrets}

\newcommand{\event}[1]{\ensuremath{\mathsf{#1}}}

\newcommand{\evtSend}{\event{Send}}
\newcommand{\evtRecv}{\event{Recv}}

\newcommand{\evtHiddenSend}{\event{HiddenSend}}

\newcommand{\evtAck}{\event{Ack}}
\newcommand{\evtRecvSecret}{\event{RecvSecret}}

\newcommand{\evtSendKey}{\event{SendKey}}
\newcommand{\evtRecvKey}{\event{RecvKey}}

\newcommand{\evtLeakKey}{\event{LeakKey}}
\newcommand{\evtLeakSecret}{\event{LeakSecret}}
\newcommand{\evtKnow}{\event{K}}

\newcommand{\partyA}{\ensuremath{A}}
\newcommand{\partyB}{\ensuremath{B}}

%% file: abstract.tex
\begin{abstract}
Modern end-to-end encryption relies almost exclusively on public-key cryptography for key establishment, creating a single class of security assumptions threatened by quantum computing, cryptanalysis, and compromised trust.
To hedge against these threats, we advocate complementary key establishment under diverse security assumptions by combining multipath transmission with high-speed continuous key agreement.
Rather than assuming a permanently unobserved path, this approach expands an adversary's interception burden across space (path diversity) and time, exploiting the difficulty of losslessly capturing high-volume traffic.

We present \protocolname, an asynchronous, symmetric-only continuous key agreement protocol resilient to arbitrary packet loss and reordering.
Incorporating a single key update missed by the adversary guarantees secrecy and authenticity for all subsequent keys.
Because \protocolname uses only symmetric encryption and hash functions, it avoids public-key hardness assumptions and sustains 1,000 key updates per second using 0.5\% of an Apple M4 core across both endpoints and 0.94~Mbit/s per direction (at a 50~ms round-trip time).
Integrated alongside existing protocols, \protocolname increases the cost of compromising long-lived sessions, because an adversary must both break public-key establishment and maintain continuous, lossless observation across all paths.
\end{abstract}

%% file: sections/introduction.tex
\section{Introduction}

Modern Internet communication faces persistent threats from powerful adversaries capable of infiltrating network backbones and eavesdropping on traffic at scale.
These adversaries range from intelligence agencies~\cite{landau2013making, MacAskill2013Tempora, MarquisBoire2015XKeyscore} to foreign state-sponsored actors conducting deep telecommunications intrusions~\cite{cisa2025salttyphoon}.
Although end-to-end encryption protects communication confidentiality, widely used protocols almost exclusively rely on public-key cryptography for key establishment~\cite{donenfeld_wireguard_2017, rfc8446, gordon_formal}.
This reliance creates a single point of failure tied to the security of the chosen public-key cryptography scheme.
Specifically, public-key primitives lack unconditional security proofs and remain vulnerable to quantum computing~\cite{shor1994algorithms}, classical cryptanalysis~\cite{adrian_imperfect_2015, dodis_breaking_2022}, and compromised trust in key distribution~\cite{birgelee2018bamboozling, prins2011diginotar}.
More recently, AI-assisted research has accelerated cryptanalysis, including efforts targeting post-quantum cryptography~\cite{antOAI2026, AntLatice, CIRG}.
Consequently, an adversary can adopt a ``harvest-now, decrypt-later'' strategy, recording encrypted traffic today to decrypt it once the underlying public-key cryptography is no longer secure.

To hedge against the single reliance on the security of public-key cryptography, we argue that key establishment should rely on diverse and independent assumptions.
A promising alternative to achieving confidentiality without public-key cryptography, even without encryption, is using \emph{multipath transmission}.
Multipath transmission splits traffic across multiple paths, which allows communicating parties to achieve information-theoretic confidentiality, provided an eavesdropper does not observe all paths necessary to reconstruct the original message~\cite{lou2001multipath, cohen_network_2021}.

Multipath transmission is increasingly practical due to advancement in networking protocols.
At the transport layer, Multipath TCP~\cite{rfc8684} and Multipath QUIC~\cite{rfc10069} are standardized and deployed in industry~\cite{zheng2021xlink, aschenbrenner2021single}.
At the routing layer, segment routing~\cite{filsfils2018segment} enables intra-domain multipath forwarding, whereas various next-generation architectures support inter-domain multipath routing~\cite{yang_nira_2007, godfrey2009pathlet, zhang2011scion}.
Internet measurements further confirm substantial path diversity~\cite{muhlbauer2006building, vasudevan2007disjointness, costea2018secure}, enabling endpoints to select disjoint paths and reduce the likelihood that a single adversary observes all traffic.

Existing multipath confidentiality protocols, however, have two fundamental limitations.
First, confidentiality only holds when the adversary maintains an incomplete view of the paths, which might not always be true when the available paths become fewer, or the adversary gains more visibility into the network. 
Second, active adversaries can disrupt communication by dropping packets because prior work relies on secret-sharing, which requires a threshold number of shares to arrive before a message can be reconstructed.
Packet loss either stalls delivery or forces a fallback to fewer paths, increasing the probability that an adversary observes the remaining traffic.

In this paper, we address both of these limitations.
Our core idea is to expand the adversary's interception burden across both \emph{space} (all paths) and \emph{time} (all traffic sent).
We address the first limitation by using multipath transmission to establish a shared key through continuous key updates---a paradigm known as \emph{continuous key agreement (CKA)}.
To derive the shared key, the adversary must continuously capture all key updates without a single miss, which is operationally challenging at scale~\cite{MacAskill2013Tempora, MarquisBoire2015XKeyscore}.
Unlike threshold secret sharing, which requires a minimum number of shares to arrive, CKA requires the communicating parties to agree on the order of incorporated key updates.
To the best of our knowledge, existing CKA protocols~\cite{alwen2019double} rely on in-order delivery and therefore still suffer from the second limitation: an adversary can stall key updates by dropping or delaying packets.

\begin{figure}[t]
  \centering
  \input{sections/diagrams/omia}
  \caption{Two-party continuous key agreement over multipath transmission. The key $K_i$ is continuously updated using key exchange update messages $u_i$ and a key derivation function: $K_i = \kdf(K_{i-1}, u_i)$. A local adversary may observe all paths but fail to intercept and store all traffic, whereas a remote adversary may observe only a subset of paths. Against both adversaries, a single missed key update suffices to restore secrecy, even if a previous key such as $K_0$ is exposed.}
  \label{fig:one-miss}
\end{figure}
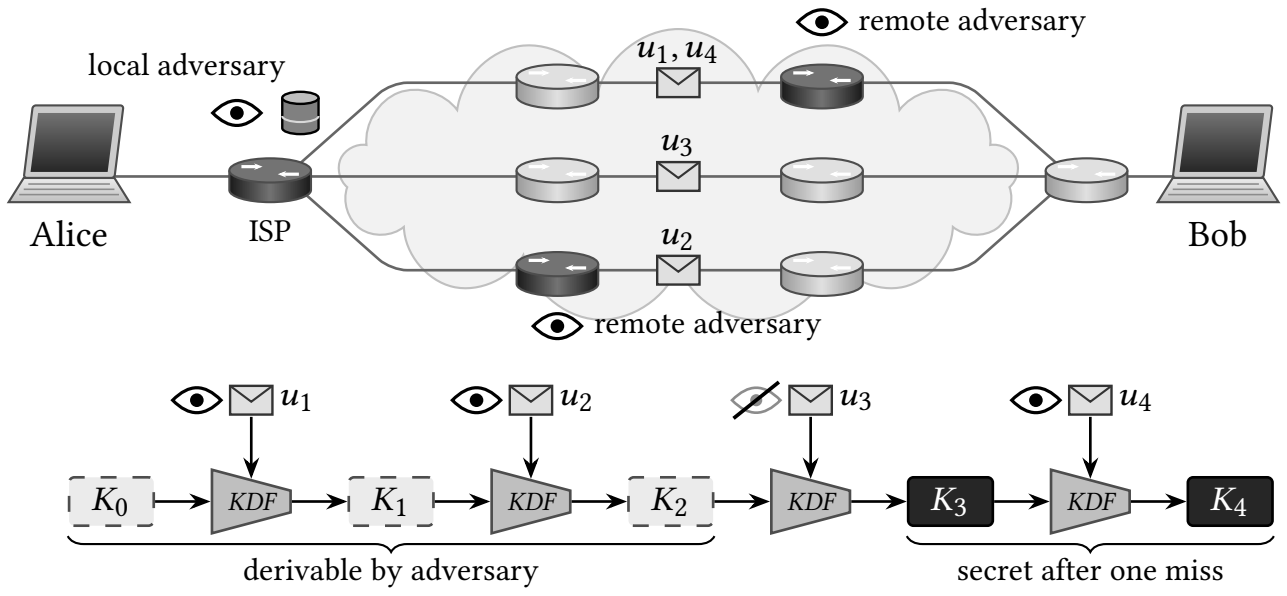

We present \protocolname (One Miss Is All you need), a high-speed CKA protocol that uses only symmetric cryptography and is resilient to arbitrary packet loss and reordering.
\protocolname supports asynchronous, bidirectional key agreement, enabling endpoints to incorporate fresh entropy continuously without blocking on lost or out-of-order messages.
Among the exchanged updates, incorporating a single update missed by the adversary guarantees key secrecy and message authenticity (\cref{fig:one-miss}).
Constructed exclusively with symmetric primitives and hash functions, \protocolname avoids the computational hardness assumptions of public-key cryptography and incurs minimal computational overhead.
This efficiency enables far higher key update rates than CKA protocols built on post-quantum public-key cryptography.

Integrated alongside asymmetric protocols, \protocolname increases the operational cost of compromising long-lived sessions, because an adversary must both break the asymmetric key establishment and maintain continuous, lossless interception across all paths.
Moreover, even if an active adversary compromises the asymmetric key establishment, \protocolname automatically recovers security once endpoints incorporate a single unobserved update.

\paragraph{Contributions}
Concretely, we provide three contributions:
\begin{itemize}
\item \textbf{High-Speed Continuous Key Agreement}:
We introduce a new key establishment protocol, \protocolname, that provides security based on the assumption of incomplete adversarial observation.
In particular when paired with existing public key cryptography-based protocols, it can provide defense-in-depth security and under complementary assumptions.
\protocolname is a high-speed, symmetric-only continuous key agreement protocol that operates asynchronously and tolerates arbitrary packet loss.
\item \textbf{Formal Analysis}:
We provide formal and machine-checked proof of \protocolname{}'s correctness and security.
We establish the precise conditions under which endpoints consistently incorporate exchanged entropy and under which \protocolname provides key secrecy and message authenticity.
\item \textbf{Prototype Implementation}:
We provide a prototype implementation of \protocolname, which demonstrates that \protocolname sustains high key update rates with low computational overhead, even under substantial message loss and reordering.
\end{itemize}

\paragraph{Structure}
We first introduce the two core concepts behind \protocolname in \cref{sec:related-work}: security based on incomplete observation and continuous key agreement, and discuss their limitations in achieving security without public-key cryptography.
We then formulate the problem in \cref{sec:cka}: how can we achieve continuous key agreement without public-key cryptography by exploiting the adversary's incomplete observation?
In \cref{sec:design-overview}, we present the design intuition behind achieving continuous key agreement while tolerating arbitrary message loss, followed by the concrete protocol description in \cref{sec:omia-details}.
Importantly, we formally analyze the correctness and security properties of \protocolname with machine-checked proofs (\cref{sec:formal}).
Finally, using our prototype implementation in Go, we demonstrate that \protocolname is computationally efficient enough to sustain 1,000 key updates per second (\cref{sec:evaluation}).

\paragraph{Artifacts}
We provide our Go implementation~\cite{omia_artifact_go}, the Lean proof of the correctness properties~\cite{omia_artifact_lean}, and the Tamarin proof of the security properties~\cite{omia_artifact_tamarin}.

%% file: sections/diagrams/omia.tex
\input{sections/diagrams/kdf_styles}
\tikzset{
  >={Stealth[length=4pt]},
  every node/.style={font=\scriptsize, inner sep=1pt},
  pics/laptop/.style={code={
    \filldraw[draw=black!70, line width=0.4pt, fill=black!20, rounded corners=0.6pt]
      (-0.30,0.04) -- (0.30,0.04) -- (0.36,0.52) -- (-0.24,0.52) -- cycle;
    \shade[top color=black!55, bottom color=black!85]
      (-0.255,0.08) -- (0.255,0.08) -- (0.305,0.47) -- (-0.205,0.47) -- cycle;
    \filldraw[draw=black!70, line width=0.4pt, top color=black!8, bottom color=black!25]
      (-0.30,0.04) -- (0.30,0.04) -- (0.40,-0.12) -- (-0.40,-0.12) -- cycle;
    \foreach \i in {0,1,2}{ \draw[black!45, line width=0.3pt]
      ($(-0.27,0.0)+(-0.03*\i,-0.035*\i)$) -- ($(0.27,0.0)+(0.03*\i,-0.035*\i)$); }
  }},
  pics/router/.style 2 args={code={
    \shade[left color=#2, right color=#2, middle color=#1]
      (-0.27,0) -- (-0.27,-0.13) arc (180:360:0.27 and 0.08) -- (0.27,0) -- cycle;
    \draw[black!70, line width=0.4pt]
      (-0.27,0) -- (-0.27,-0.13) arc (180:360:0.27 and 0.08) -- (0.27,0);
    \filldraw[draw=black!70, line width=0.4pt, fill=#1] (0,0) ellipse (0.27 and 0.08);
    \draw[white, line width=0.6pt, -{Stealth[length=1.6pt]}] (-0.19,0.025) -- (-0.05,0.025);
    \draw[white, line width=0.6pt, -{Stealth[length=1.6pt]}] (0.19,-0.025) -- (0.05,-0.025);
  }},
  pics/eye/.style={code={
    \draw[black, line width=0.6pt, fill=white] (-0.16,0) .. controls (-0.05,0.11) and (0.05,0.11) .. (0.16,0)
      .. controls (0.05,-0.11) and (-0.05,-0.11) .. cycle;
    \fill[black] (0,0) circle (0.045);
  }},
  pics/noeye/.style={code={
    \draw[black!45, line width=0.5pt, fill=white] (-0.16,0) .. controls (-0.05,0.11) and (0.05,0.11) .. (0.16,0)
      .. controls (0.05,-0.11) and (-0.05,-0.11) .. cycle;
    \fill[black!45] (0,0) circle (0.04);
    \draw[black, line width=0.7pt] (-0.15,-0.12) -- (0.15,0.12);
  }},
  pics/disk/.style={code={
    \filldraw[draw=black, line width=0.45pt, fill=black!50]
      (-0.12,0.1) -- (-0.12,-0.1) arc (180:360:0.12 and 0.04) -- (0.12,0.1);
    \filldraw[draw=black, line width=0.45pt, fill=black!25] (0,0.1) ellipse (0.12 and 0.04);
    \draw[black!15, line width=0.4pt] (-0.12,-0.02) arc (180:360:0.12 and 0.04);
  }},
  known/.style={key, draw=black!70, dashed, fill=black!8},
  secret/.style={key, draw=black, fill=black!85, text=white},
}

\begin{tikzpicture}

\def\ya{0.62}\def\yb{0}\def\yc{-0.62}
\node[cloud, cloud puffs=13, aspect=2.6, minimum width=4.5cm, minimum height=1.95cm,
      fill=black!5, draw=black!25, line width=0.4pt] at (4.35,0) {};

\draw[black!60, line width=0.5pt] (0.45,0) -- (1.55,0);
\draw[black!60, line width=0.5pt] (7.15,0) -- (7.75,0);
\foreach \y in {\ya,\yb,\yc}{
  \draw[black!60, line width=0.5pt, rounded corners=3pt] (1.75,0) -- (2.45,\y) -- (6.25,\y) -- (6.95,0);
}
\foreach \y/\p/\u in {\ya/1/{u_1,u_4}, \yb/2/{u_3}, \yc/3/{u_2}}{
  \node[anchor=south] at (2.95,\y) {};
  \pic at (4.35,\y) {msg};
  \node[anchor=south] at (4.35,\y+0.09) {$\u$};
}

\pic at (0.32,-0.05) {laptop};
\node[font=\footnotesize] at (0.32,-0.38) {Alice};
\pic at (7.92,-0.05) {laptop};
\node[font=\footnotesize] at (7.92,-0.38) {Bob};

\pic at (1.65,0.04) {router={black!55}{black!90}};
\node at (1.65,-0.36) {ISP};
\pic at (1.43,0.42) {eye};
\pic at (1.85,0.42) {disk};
\node[align=center, anchor=south] at (1.1,0.58) {local adversary};

\pic at (7.05,0.04) {router={black!12}{black!40}};
\pic at (3.55,\yb+0.04) {router={black!12}{black!40}};
\pic at (5.3,\yb+0.04) {router={black!12}{black!40}};
\pic at (5.3,\yc+0.04) {router={black!12}{black!40}};
\pic at (3.55,\ya+0.04) {router={black!12}{black!40}};
\pic at (5.3,\ya+0.04) {router={black!55}{black!90}};
\pic at (5.3,\ya+0.4) {eye};
\node[anchor=west] at (5.5,\ya+0.4) {remote adversary};
\pic at (3.55,\yc+0.04) {router={black!55}{black!90}};
\pic at (3.55,\yc-0.37) {eye};
\node[anchor=west] at (3.75,\yc-0.37) {remote adversary};

\def\ky{-2.15}\def\uy{-1.48}
\node[known] (K0) at (0.6,\ky) {$K_0$};
\foreach \t/\p/\s in {1/1/c,2/3/c,3/2/m,4/1/c}{
  \pgfmathsetmacro{\xk}{0.6+\t*1.85}
  \pgfmathsetmacro{\xf}{\xk-0.925}
  \node[kdf] (F\t) at (\xf,\ky) {KDF};
  \pic at (\xf,\uy) {msg};
  \node[anchor=west] at (\xf+0.15,\uy) {$u_{\t}$};
  \if\s c \pic at (\xf-0.36,\uy) {eye}; \else \pic at (\xf-0.36,\uy) {noeye}; \fi
  \draw[->, line width=0.5pt] (\xf,\uy-0.11) -- (F\t.north);
  \ifnum\t<3 \node[known] (K\t) at (\xk,\ky) {$K_{\t}$};
  \else      \node[secret] (K\t) at (\xk,\ky) {$K_{\t}$};\fi
}
\draw[->, line width=0.5pt] (K0) -- (F1);
\foreach \a/\b in {1/2,2/3,3/4}{ \draw[->, line width=0.5pt] (F\a) -- (K\a); \draw[->, line width=0.5pt] (K\a) -- (F\b); }
\draw[->, line width=0.5pt] (F4) -- (K4);

\draw[decorate, decoration={brace, mirror, amplitude=3pt}, line width=0.4pt]
  ($(K0.south west)+(0,-0.06)$) -- ($(K2.south east)+(0,-0.06)$)
  node[midway, below=3pt] {derivable by adversary};
\draw[decorate, decoration={brace, mirror, amplitude=3pt}, line width=0.4pt]
  ($(K3.south west)+(0,-0.06)$) -- ($(K4.south east)+(0,-0.06)$)
  node[midway, below=3pt, align=center] {secret after one miss};

\end{tikzpicture}

%% file: sections/related_work.tex
\section{Background and Related Work} \label{sec:related-work}

\subsection{Security from Incomplete Observation}

\subsubsection{Multipath Transmission}\label{sec:related-work-multipath}
Several systems exploit the observation that an adversary may monitor only a subset of the paths between two endpoints.
Multipath data-protection schemes distribute traffic across paths using secret sharing~\cite{shamir1979share, lou2004spread}, information dispersal~\cite{rabin1990information, faisal_sdtp_2015, papadimitratos_secure_2006}, network coding~\cite{xu_secure_2013, ouyang_network_2024, noura_network_2022, cohen_network_2021}, or direct packet scheduling such as MACHETE~\cite{raposo_machete_2016}.
Threshold secret sharing, however, introduces an availability weakness: an active adversary can prevent message reconstruction by dropping enough shares, because the receiver requires a threshold number of shares to recover the original message.
Consequently, these schemes are sensitive to packet loss and heterogeneous path characteristics.
In particular, varying transmission delays can cause head-of-line blocking while the receiver waits for sufficient shares~\cite{raposo_machete_2016}.

Multipath transmission has also been used to strengthen authenticated key exchange.
Secure opportunistic multipath key exchange~\cite{costea2018secure} forces an adversary to act simultaneously on all paths to execute a man-in-the-middle attack, but still requires strong assumptions on the adversary's spatial coverage.
\protocolname improves upon this line of work by introducing high-speed, symmetric-only continuous key agreement, which avoids public-key hardness assumptions, provides quantum resilience, and tolerates stronger adversaries.

All of these prior schemes assume that the adversary cannot observe or modify traffic on all paths.
Although this assumption is reasonable against remote adversaries such as transit autonomous systems (ASes), it is unrealistic against local adversaries such as ISPs that control all paths.
In contrast, \protocolname combines multipath transmission with continuous key updates, requiring the adversary to capture every update without a single miss.
This substantially increases the operational difficulty of interception, because large-scale capture systems are imperfect in practice~\cite{rfc7624}.

\subsubsection{Bounded Storage}
The bounded-storage model similarly derives security from physical limits on what an adversary can retain rather than from computational hardness~\cite{maurer1992conditionally, aumann2002everlasting}.
These works demonstrate that information unavailable to an adversary during transmission remains secure even if the adversary's computational capabilities later increase.
\protocolname shares this high-level perspective, but relies on incomplete \emph{network observation} rather than bounded storage: security recovers as soon as a fresh key update reaches the peer without entering the adversary's view.

\subsection{Continuous Key Agreement}

Against powerful adversaries capable of compromising endpoint keys, continuous key agreement (CKA) limits the impact of key exposure by continuously evolving shared session keys.

\emph{Forward secrecy} protects previously established keys against subsequent compromises~\cite{gunther1989identity} through one-way key derivation and secure deletion of old keys.
\emph{Post-compromise security} re-establishes secrecy after a compromise~\cite{cohn-gordon_post-compromise_2016} by updating the shared key using fresh entropy unknown to the adversary.

Existing CKA protocols typically rely on public-key cryptography to derive fresh entropy for key updates.
Examples include Diffie--Hellman key exchange in Off-the-Record Messaging~\cite{borisov_off--record_2004}, elliptic-curve Diffie--Hellman in Signal's Double Ratchet, and ML-KEM Braid in Signal's Sparse Post-Quantum Ratchet~\cite{perrin2025doubleRatchet}.
Another key dimension of CKA is the underlying communication model.
Bidirectional Asynchronous Ratcheted Key Agreement~\cite{durak2019bidirectional} allows either endpoint to advance keys independently, but assumes a reliable lower layer that recovers lost messages and restores their order.

\protocolname differs from existing CKA protocols in both its adversary and communication models.
Instead of relying on public-key cryptography to protect exchanged secrets, \protocolname exploits incomplete adversarial observation to inject fresh entropy unknown to the adversary, enabling high-speed, symmetric-only updates.
Furthermore, key update messages may be permanently lost or reordered and are deliberately not retransmitted.
This design requires a synchronization mechanism that enables the receiver to incorporate delivered updates independently while allowing the sender to reconstruct the same key update history.

\subsection{Key Infection Protocols}
Anderson et al.~\cite{anderson2004key} proposed key infection for sensor networks, in which nodes disseminate symmetric keys in the clear under the assumption that a passive adversary monitors only a fraction of links.
In that model, key updates and multipath routing contribute to secrecy amplification.
\protocolname shares the premise that an adversary may not observe every path, but targets high-speed CKA over lossy, reordering channels and recovers message authenticity against active adversaries after a single unobserved update.
Furthermore, \protocolname is formally verified.

%% file: sections/problem_definition.tex
\section{Design Goals}
\label{sec:cka}

OMIA's design goal is to provide security whenever an adversary cannot capture all traffic on all paths.
To facilitate that the adversary cannot capture all traffic, OMIA frequently exchanges new key material while permitting arbitrary message loss, replay, and reordering.
OMIA's correctness is consequently not straightforward.
In this section, we present OMIA's threat model, and our requirements on its correctness and security.
We will provide proof of both OMIA's correctness and security in Sections~\ref{sec:correctness} and \ref{sec:security-analysis} respectively.

\subsection{Correctness}
\label{sec:correctness-req}

At its heart, OMIA is a key agreement protocol.
An initiator and a responder each maintain a key for encrypting messages and a set of keys for decrypting messages.
The latter is a set as a client can never be fully sure which exact key their peer will use for message encryption.
OMIA uses these keys to encrypt and decrypt OMIA messages themselves, but they can also be used to establish a shared key for use in other protocols.
For OMIA's correctness, we require:
\begin{description}[leftmargin=0pt,itemsep=1ex]
    \item[Correctness] Every sent message can be decrypted by the peer.
    \item[Continuous evolution] Each peer's encryption and decryption keys continuously evolve, i.e., the protocol cannot enter a blocking state where one peer repeatedly uses the same key.
\end{description}

OMIA aims to provide the above guarantees under arbitrary message loss and reordering and assuming that messages may be delivered multiple times or replayed.

\subsection{Security}

\subsubsection{Threat Model and Assumptions}
\label{sec:threat_model}

For OMIA's security guarantees, we consider an active network adversary who, by default, can observe, delay, drop, and modify all sent messages as well as inject their own messages.
In addition, the adversary may compromise any protocol participant at any time, which we will account for in the formalization of our security guarantees.

We only assume that the adversary is not active on all paths at all times.
We state this assumption equivalently and more constructively in terms of message delivery as \emph{hidden delivery}: At least one protocol message will be delivered successfully and unobserved by the adversary to the intended receiver.


\subsubsection{Security Requirements}
\label{problem:properties}

Within the adversary model described above, we aim to provide a secure communication channel between two parties, i.e., a channel that provides authentic and confidential communication.
Consequently, we require:

\begin{description}[leftmargin=0pt,itemsep=1ex]
    \item[Key secrecy] Established keys remain confidential and only known only to protocol participants.
    OMIA provides key secrecy also assuming past or future compromise of the relevant peer's, i.e., it provides \emph{forward secrecy} and \emph{post-compromise security}~\cite{cohn-gordon_post-compromise_2016}.
    
    \item[Agreement] Protocol participants can authentically communicate with one another.
    Whenever one peer receives a packet, which they believe to be sent by their peer, it is indeed sent by their peer.
    Following the terminology of \citeauthor{lowe1997hierarchy}, OMIA should provide \emph{non-injective agreement}~\cite{lowe1997hierarchy}.
\end{description}





%% file: sections/overview.tex
\section{\protocolname: \protocolnamelong}
\label{sec:design-overview}

We present \protocolname, a loss-tolerant CKA protocol built exclusively from symmetric-key cryptography and a key derivation function.
Establishing a shared secret using symmetric cryptography alone is impossible over a fully insecure channel without an initially shared secret or additional assumptions~\cite{schmidt2010impossibility}.
Under the \emph{hidden delivery} assumption, however, a single fresh secret unknown to the adversary suffices to establish secret keys.
The core challenge is to ensure consistent key agreement and incorporate honestly delivered secrets despite arbitrary message loss and reordering, including losses caused by active interference.
Below, we first outline our design principles and then present an overview of the \protocolname protocol.

\subsection{Design Principles}

\subsubsection{Symmetric Key Exchange}
Prior work demonstrates that multipath transmission can achieve perfect secrecy~\cite{lou2001multipath}, providing security even against computationally unbounded adversaries.
Threshold-based secret-sharing approaches, however, remain vulnerable to adversarial message dropping.
By relaxing the secrecy goal from perfect to computational secrecy, \protocolname exploits incomplete adversarial observation to establish secret keys using only a key derivation function.
This relaxation yields a simple, high-speed design while preserving resilience against attacks using quantum computers.
Combined with authenticated encryption, the established keys protect subsequent communication without requiring every message to remain unobserved.
Continuous key evolution further provides forward secrecy and post-compromise security using exclusively symmetric-key cryptography.

\subsubsection{Arbitrary Loss Tolerance}
Unlike threshold-based multipath schemes that stall under adversarial dropping, \protocolname exchanges independent secrets, each providing sufficient entropy to derive a new key.
To exploit this independence, the protocol must incorporate each delivered secret regardless of the loss or reordering of other key update messages.
\protocolname, therefore, decouples key-update generation from incorporation, enabling endpoints to advance their directional key chains asynchronously.
The remaining challenge is to ensure that both endpoints incorporate the same secrets in the same order without relying on reliable message delivery.

\subsection{Design Overview}
Below, we explain how \protocolname handles lost and reordered messages and achieves key secrecy without asymmetric cryptography.

\subsubsection{Asynchronous Directional Keys}
To tolerate arbitrary packet loss, the receive operation of \protocolname outputs two keys instead of one: a sending key and a receiving key.
Each key update message serves two purposes: it carries a fresh secret to advance the receiver's receiving key and provides feedback to advance the receiver's sending key.
Separating these two keys enables endpoints to evolve their directional key chains independently of one another without imposing a global ordering on bidirectional updates.

\subsubsection{Cumulative History and Double Acknowledgment}
\label{sec:overview:double-ack}

To derive identical keys, both endpoints must incorporate the same secrets in the same order.
Meeting this requirement is challenging because we explicitly avoid relying on reliable transport protocols.
To address this challenge, \protocolname maintains a \emph{history}---an ordered list of accepted key update identifiers.
Upon successfully processing a message, the receiver incorporates the received secret into its receiving key and appends the message identifier to its history.
Each outgoing message carries the current history as a cumulative acknowledgment, informing the remote peer which previously generated secrets were incorporated and in what order.
Upon receiving this history, the remote peer incorporates the acknowledged secrets into its sending key in the exact same order.

For example, suppose $\partyA$ generates two messages, $T_{\partyA}^1$ and $T_{\partyA}^2$, which $\partyB$ receives in reverse order.
$\partyB$ incorporates the secret from $T_{\partyA}^2$ before that of $T_{\partyA}^1$ and records this order in its update history.
Upon receiving $\partyB$'s history, $\partyA$ incorporates the corresponding secrets in the same order, deriving the identical sequence of keys.
Thus, both endpoints consistently derive shared keys without requiring in-order delivery.

Because acknowledgments may themselves be lost or reordered, each outgoing message cumulatively acknowledges all accepted updates.
A subsequent message, therefore, conveys the acknowledgment information carried by earlier lost messages.
Once the sender incorporates the acknowledged secrets, it reports its progress in subsequent messages, enabling the receiver to identify obsolete history entries.
We refer to this mechanism as \emph{double acknowledgment}, because it enables the receiver to prune its history without preventing the sender from incorporating outstanding updates.

\subsubsection{Key Retention}
\label{sec:overview:concurrent}

\protocolname does not wait for an acknowledgment before generating the next key update message.
Either endpoint can therefore initiate updates independently, enabling key agreement to continue despite packet loss and allowing multiple updates to remain in flight concurrently.

Whereas the receiver advances its receiving key upon each successfully processed message, the sender advances its sending key only after learning which of its previously generated secrets were incorporated.
Consequently, the sender may continue generating messages under an earlier key that the receiver has already advanced beyond.

To support this asynchronous operation, the receiver retains previously derived receiving keys to process messages encrypted under earlier sending keys.
Similarly, the sender retains previously generated secrets until they are incorporated into its sending key, enabling it to process delayed acknowledgments.

Retaining these states indefinitely would allow processing arbitrarily delayed messages, but is impractical.
We, therefore, adopt a sliding-window approach in our implementation to bound state size.
Messages whose required state has already been evicted can no longer be processed.
We detail the corresponding state-retention policies in \cref{sec:state-management}.

%% file: sections/protocol.tex
\section{Protocol Details}
\label{sec:omia-details}

\Cref{tab:notations} summarizes the notation used throughout this paper, and \cref{fig:cmrt_protocol} presents the pseudocode of \protocolname.

\begin{table}[t]
\centering
\footnotesize
\caption{Notation}
\label{tab:notations}
\begin{tabularx}{\columnwidth}{@{}p{2.35cm}X@{}}
\toprule
\textbf{Notation} & \textbf{Description} \\
\midrule
$k' \gets \kdf(k,s)$ & Derive key $k'$ from key $k$ and secret $s$. \\
$c \gets \enc(k,\mathit{ad},m)$ & Encrypt plaintext $m$ with key $k$ and associated data $\mathit{ad}$. \\
$m \gets \dec(k,\mathit{ad},c)$ & Authenticate and decrypt $c$ with key $k$ and associated data $\mathit{ad}$. Return $\perp$ on failure. \\
$s \sample S$ & Sample $s$ uniformly from $S$. \\
\midrule
$D[k] \gets v$ & Store value $v$ under key $k$ in dictionary $D$. \\
$v \gets D[k]$ & Retrieve the value stored under key $k$ in $D$. \\
$\mathsf{dom}(D)$ & Set of keys in dictionary $D$. \\
$A[i]$ & Element at zero-based index $i$. The index $-1$ denotes the last element. \\
$A \concat x$ & Append $x$ to sequence $A$. \\
$A[i:j]$, $A[i:]$ & Slice from index $i$ up to, but excluding, $j$, or through the end. \\
\midrule
$\gamma$ & Protocol state of one party. \\
$\secpar$ & Security parameter in bits. \\
$\sessionId$ & Session identifier. \\
$\role$ & Party's role in the session, either $0$ or $1$. \\
$T=(c,\keyId)$ & Protocol message carrying ciphertext $c$ and sending-key epoch $\keyId$. \\
$m$ & Plaintext payload of a protocol message. \\
$\pid$ & Update identifier, unique within a sending session. \\
$s$ & Fresh secret generated for an update. \\
\midrule
$\encKey,\decKey$ & Current sending and receiving keys, respectively. \\
$\encKeyId,\decKeyId$ & Current sending and receiving epochs, respectively. \\
$\decKeyMap$ & Retained receiving keys indexed by epoch. \\
$\nonceDict$ & Pending secrets indexed by update identifier. \\
$\decKeyLedger$ & Retained sequence of peer update identifiers in acceptance order. \\
$\skipN$ & Number of entries trimmed from the beginning of the update history. \\
\midrule
$W$ & Replay-window width, with $W=0$ denoting unbounded retention. \\
$h$ & Highest accepted update identifier. \\
$\ell$ & Replay cutoff, below which identifiers are rejected. \\
$\mathcal{R}$ & Set of accepted identifiers within the replay window. \\
\bottomrule
\end{tabularx}
\end{table}

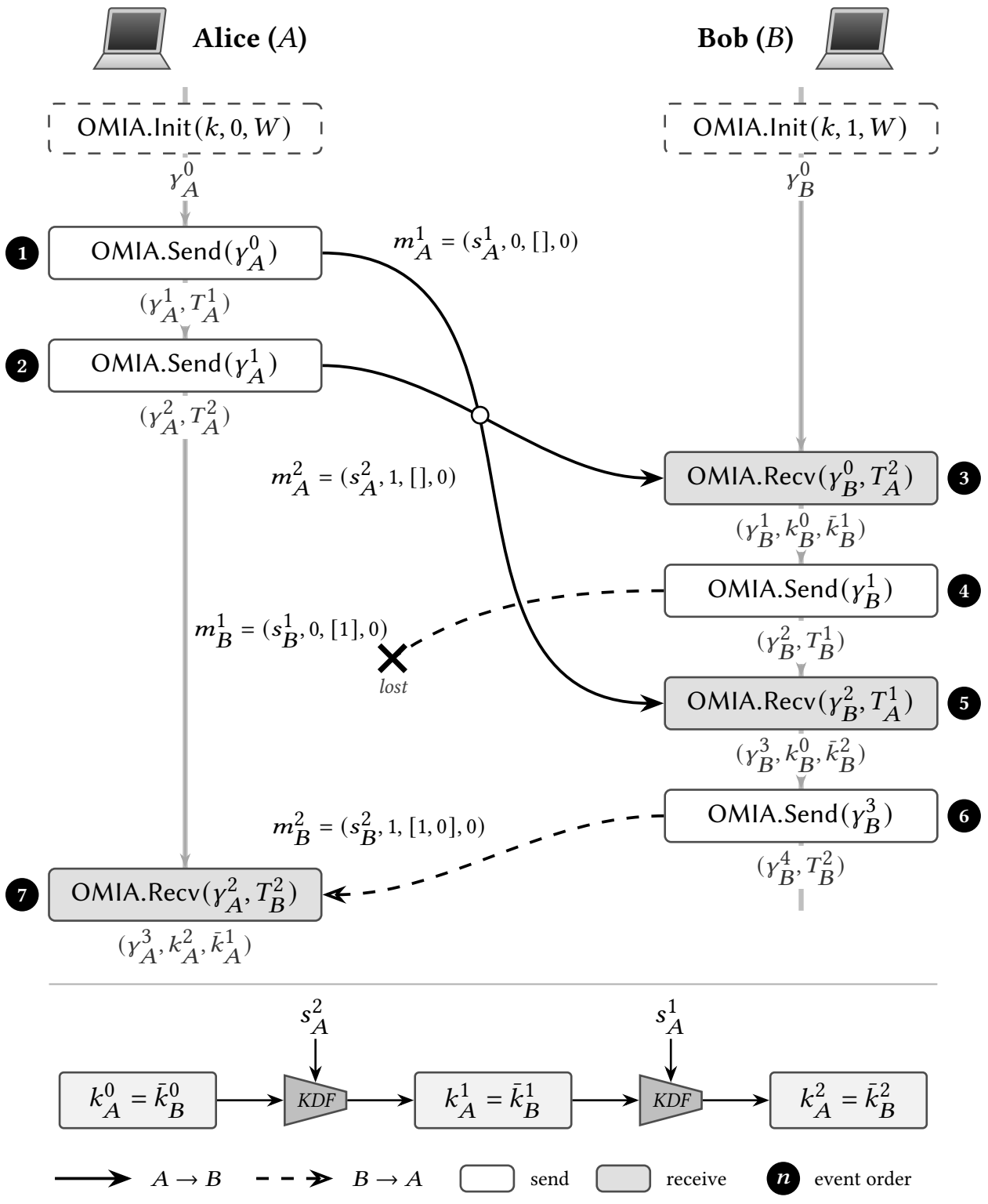
\begin{figure}[t]
    \centering
    \input{sections/diagrams/protocol_diagram}
    \caption{Reordering and loss in \protocolname with $W \ge 2$.
    Message arrows show the payload $m=(s,\pid,\decKeyLedger,\skipN)$ before encryption. Each message $T=(c,\keyId)$ carries the ciphertext and sending epoch.
    Bob accepts Alice's second message first. His first reply is lost, but his next reply carries $[1,0]$. Alice applies $s_A^2$ and then $s_A^1$ to derive the same key as Bob.}
    \label{fig:ccka-diagram}
\end{figure}

\subsection{Definition of \protocolname}\label{sec:omia-syntax}

\protocolname provides loss-tolerant, asynchronous CKA between two parties: either party can generate a key update message, and the peer processes it to derive the next key.
Akin to bidirectional asynchronous ratcheted key agreement~\cite{durak2019bidirectional}, \protocolname enables either party to initiate key updates independently without waiting for a response.

We define \protocolname through the following three algorithms:
\begin{itemize}
    \item $\gamma \gets \ltackamath.\init(k,\role,W)$: a deterministic algorithm that takes a shared secret $k$, a role $\role \in \{0,1\}$, and a replay-window width $W$, and outputs the initial state $\gamma$.
    \item $(\gamma', T) \sample \ltackamath.\send(\gamma)$: a randomized algorithm that takes a state $\gamma$ and outputs an updated state $\gamma'$ and a key update message $T$.
    \item $(\gamma', \encKey, \decKey) \gets \ltackamath.\receive(\gamma, T)$: a deterministic algorithm that takes a state $\gamma$ and a key update message $T$, and outputs an updated state $\gamma'$ together with a pair of keys $\encKey$ and $\decKey$.
\end{itemize}

As shown in \cref{fig:ccka-diagram}, each party maintains two keys: a current sending key $\encKey$ and a latest receiving key $\decKey$ derived from the peer's updates.
In this example, $\partyA$ independently generates two key update messages, $T_{\partyA}^1$ and $T_{\partyA}^2$, which arrive at $\partyB$ in reverse order.
Upon receiving $T_{\partyA}^2$, $\partyB$ advances its receiving key to $\decKey_{\partyB}^1$ and sends a feedback message $T_{\partyB}^1$, which is lost.
When the delayed message $T_{\partyA}^1$ arrives, $\partyB$ processes it using its retained receiving key $\decKey_{\partyB}^0$ and advances its receiving key to $\decKey_{\partyB}^2$.

The subsequent message $T_{\partyB}^2$ cumulatively acknowledges both updates in their reception order.
Upon processing $T_{\partyB}^2$, $\partyA$ incorporates its two previously generated secrets in the same order, advancing its sending key to $\encKey_{\partyA}^2$.
Simultaneously, the fresh secret carried by $T_{\partyB}^2$ advances $\partyA$'s receiving key to $\decKey_{\partyA}^1$.

\input{sections/diagrams/protocol}

\subsection{Cryptographic Primitives}

\protocolname uses a key derivation function $\kdf: \bin^\secpar \times \bin^\secpar \rightarrow \bin^\secpar$ to derive a new key from the previous key and a freshly exchanged secret.
The function must satisfy the dual-PRF property~\cite{bellare_new_2015}, allowing the derived key to remain pseudorandom when either input provides independent secret randomness, even if the other input is known to the adversary.

To protect exchanged messages, \protocolname uses an authenticated encryption with associated data (AEAD) scheme.
The scheme provides confidentiality and authenticity under an uncompromised key and binds the associated data to the ciphertext.

\subsection{States}

Each party maintains a sending key $\gamma.\encKey$ and a receiving key $\gamma.\decKey$, with corresponding epochs $\gamma.\encKeyId$ and $\gamma.\decKeyId$, both initialized to zero.
The initial keys are derived from the same initial value $k$ using complementary role labels, such that the initial sending key of each party matches the initial receiving key of its peer.

To support concurrent key updates, each party maintains two dictionaries: $\gamma.\nonceDict$ for locally generated secrets awaiting commitment and $\gamma.\decKeyMap$ for previously derived receiving keys.
The counter $\gamma.\pid$ assigns a unique, monotonically increasing identifier to each outgoing update.

For cumulative acknowledgment and double acknowledgment, each party maintains an update history $\gamma.\decKeyLedger$ and its offset $\gamma.\skipN$.
Additionally, the party maintains replay protection state consisting of $\gamma.h$, $\gamma.\ell$, and $\gamma.\mathcal{R}$, initialized to $-1$, $0$, and $\emptyset$, respectively.
The corresponding state transitions are described below.

\subsection{Initiating Key Exchanges}

To initiate a key exchange, the sender samples a fresh secret $s$, assigns it the current identifier $\gamma.\pid$, and stores it in $\gamma.\nonceDict$.
The sender constructs a payload containing the fresh secret, its identifier, the current update history, and its offset: $m \gets (s,\gamma.\pid,\gamma.\decKeyLedger,\gamma.\skipN)$.

The sender encrypts the payload under $\gamma.\encKey$, using its role and sending epoch $\gamma.\encKeyId$ as associated data.
It then increments $\gamma.\pid$ and outputs the message $T=(c,\gamma.\encKeyId)$.
Neither directional key is advanced during this operation, allowing the sender to independently initiate multiple key exchanges without waiting for acknowledgment.

\subsection{Initiating Key Exchanges}

To initiate a key exchange, the sender samples a fresh secret $s$, assigns it the current identifier $\gamma.\pid$, and stores it in $\gamma.\nonceDict$.
The sender constructs a payload containing the fresh secret, its identifier, the current update history, and its offset: $m \gets (s,\gamma.\pid,\gamma.\decKeyLedger,\gamma.\skipN)$.

The sender encrypts $m$ under $\gamma.\encKey$, using its role and sending epoch $\gamma.\encKeyId$ as associated data.
It then increments $\gamma.\pid$ and outputs the message $T=(c,\gamma.\encKeyId)$.
Neither directional key advances during this operation, enabling the sender to initiate multiple key exchanges independently without waiting for acknowledgment.

\subsection{Processing Key Exchanges}

Upon receiving a key update message, the party executes four stages: authentication and replay protection, advancing the sending key, advancing the receiving key, and trimming the history.

\subsubsection{Authentication and Replay Protection}

Upon receiving $T=(c,\keyId)$, the party retrieves the corresponding receiving key from $\gamma.\decKeyMap[\keyId]$ and decrypts $c$ using the expected sender role and $\keyId$ as associated data.
The party rejects the message if the required receiving key is unavailable or authentication fails.

The party also rejects the message if its authenticated identifier $\pid$ falls below the replay cutoff $\gamma.\ell$ or already appears in $\gamma.\mathcal{R}$.
For a replay-window width $W>0$, the cutoff is $\gamma.\ell = \max(0,\gamma.h-W+1)$.
Setting $W=0$ keeps the cutoff at zero and retains all accepted identifiers.
The party updates the replay state only upon accepting a message, as described in Stage~3 below.

\subsubsection{Advancing the Sending Key}

The authenticated payload carries the cumulative acknowledgment of the party's previously generated updates.
Together, the advertised history offset and history length determine the peer's receiving epoch when the message was generated.

If the advertised epoch exceeds the party's current sending epoch $\gamma.\encKeyId$, the party computes the number of already committed entries to skip by subtracting the advertised offset from $\gamma.\encKeyId$.
The party rejects the message if this difference is negative, if the remaining history suffix contains duplicate identifiers, or if any identifier in the suffix lacks a corresponding secret in $\gamma.\nonceDict$.

Otherwise, the party incorporates the corresponding secrets into its sending key in the order specified by the history, incrementing $\gamma.\encKeyId$ and deleting each pending secret upon incorporation.
If the advertised epoch is at or below the current sending epoch, the acknowledgment provides no new information, and the sending key remains unchanged.

\subsubsection{Advancing the Receiving Key}

The party incorporates the fresh secret $s$ carried by the message into its receiving key: $\gamma.\decKey \gets \kdf(\gamma.\decKey,s)$.
It increments $\gamma.\decKeyId$, stores the newly derived key in $\gamma.\decKeyMap$, and appends $\pid$ to $\gamma.\decKeyLedger$.

Next, the party records the accepted identifier in $\gamma.\mathcal{R}$ and updates the highest accepted identifier: $\gamma.h \gets \max(\gamma.h,\pid)$.
For $W>0$, the party advances the replay cutoff accordingly and removes identifiers below $\gamma.\ell$ from $\gamma.\mathcal{R}$.
These identifiers remain rejected by the cutoff even after their entries are removed.

\subsubsection{Trimming the History}

The authenticated sending epoch $\keyId$ indicates how many updates the peer had committed when generating the message, serving as an acknowledgment of previously transmitted feedback.

If $\keyId>\gamma.\skipN$, the party removes the first $\keyId-\gamma.\skipN$ entries from $\gamma.\decKeyLedger$ and sets $\gamma.\skipN\gets\keyId$.
Under the consistency assumptions in \cref{sec:correctness}, the peer has already incorporated these updates into its sending key, allowing subsequent feedback messages to omit them.

Upon completing all four stages, the party outputs its updated state $\gamma$ and the two directional keys $\gamma.\encKey$ and $\gamma.\decKey$.

\subsection{State Retention}
\label{sec:state-management}

The reference protocol retains all receiving keys and each pending secret until commitment.
In practice, these states grow over time, motivating bounded retention policies.
Importantly, the retention requirements of receiving keys, pending secrets, and replay-protection state differ.

\paragraph{Receiving keys.}
The receiver may derive several new receiving keys while the sender continues transmitting messages under an earlier sending key.
Advancing the receiving epoch alone, therefore, does not imply that an earlier key is obsolete.
A bounded receiving-key window limits the key epochs under which incoming messages can be processed, potentially excluding delayed messages.

\paragraph{Pending secrets.}
Each pending secret must remain available until it is incorporated into the sending key or the session terminates.
Unlike receiving keys, prematurely evicting a pending secret can prevent the processing of subsequent cumulative acknowledgments containing its identifier, stalling further advancement of the sending key.
Neither the age of an update nor the advancement of the peer's replay window implies that the update has been committed.

\paragraph{Replay protection.}
Unlike receiving-key and pending-secret retention, replay protection can safely use a bounded window of identifiers.
Because the replay cutoff never decreases, identifiers below the cutoff remain rejected even after their entries are removed from $\gamma.\mathcal{R}$.
However, this bound also excludes previously unreceived messages arriving below the cutoff.
A window width of $W \ge D+1$ accommodates an update identifier arriving up to $D$ positions behind the highest accepted identifier, provided the other required state remains available.

Consequently, under bounded state retention, eventual inclusion requires both the original update and its subsequent feedback to remain processable upon delivery.
Delivery fairness alone does not guarantee this, because the required receiving keys or pending secrets may already have been evicted.
Retention policies must, therefore, be chosen according to the supported message delays, reordering, and feedback-delivery assumptions.

%% file: sections/diagrams/protocol_diagram.tex
\begin{tikzpicture}[
    font=\scriptsize,
    op/.style={rectangle, draw=black!70, line width=0.5pt, rounded corners=1.5pt,
               minimum height=0.42cm, minimum width=2.3cm, inner sep=2pt, align=center},
    sendop/.style={op, fill=white},
    recvop/.style={op, fill=black!12},
    initop/.style={op, fill=white, dashed},
    output/.style={fill=white, font=\tiny, text=black!80, align=center, inner sep=1pt},
    note/.style={font=\tiny\itshape, align=center, inner sep=1pt, text=black!75},
    lbl/.style={font=\tiny, inner sep=1pt},
    flow/.style={-{Stealth[length=1.2mm]}, draw=black!35, line width=0.4pt},
    msgA/.style={-{Stealth[length=2mm]}, line width=0.7pt, draw=black},
    msgB/.style={-{Stealth[length=2mm, open]}, line width=0.7pt, draw=black, dashed},
    num/.style={circle, fill=black, text=white, inner sep=0pt, minimum size=8pt, font=\tiny\bfseries},
    pics/laptop/.style={code={
      \filldraw[draw=black!70, line width=0.4pt, fill=black!20, rounded corners=0.6pt]
        (-0.30,0.04) -- (0.30,0.04) -- (0.36,0.52) -- (-0.24,0.52) -- cycle;
      \shade[top color=black!55, bottom color=black!85]
        (-0.255,0.08) -- (0.255,0.08) -- (0.305,0.47) -- (-0.205,0.47) -- cycle;
      \filldraw[draw=black!70, line width=0.4pt, top color=black!8, bottom color=black!25]
        (-0.30,0.04) -- (0.30,0.04) -- (0.40,-0.12) -- (-0.40,-0.12) -- cycle;
    }},
]
    \def\colsep{5.2}
    \def\rowsep{0.95}
    \def\yz{-1.0}   

    \pic[scale=0.8] at (-0.45,0.05) {laptop};
    \node[anchor=west, font=\footnotesize\bfseries] at (-0.05,0.2) {Alice ($\partyA$)};
    \pic[scale=0.8] at (\colsep+0.45,0.05) {laptop};
    \node[anchor=east, font=\footnotesize\bfseries] at (\colsep+0.05,0.2) {Bob ($\partyB$)};
    \draw[black!25, line width=1.2pt] (0,-0.2) -- (0,{\yz-6*\rowsep-0.45});
    \draw[black!25, line width=1.2pt] (\colsep,-0.2) -- (\colsep,{\yz-6*\rowsep-0.45});

    \node[initop] (A_Init) at (0,-0.55) {$\omia.\init(k,0,W)$};
    \node[output, below=0.02cm of A_Init] (A_Init_Out) {$\gamma_{\partyA}^0$};
    \node[initop] (B_Init) at (\colsep,-0.55) {$\omia.\init(k,1,W)$};
    \node[output, below=0.02cm of B_Init] (B_Init_Out) {$\gamma_{\partyB}^0$};

    \node[sendop] (A_Send1) at (0,{\yz-0.6}) {$\omia.\send(\gamma_{\partyA}^0)$};
    \node[output, below=0.02cm of A_Send1] (A_Send1_Out) {$(\gamma_{\partyA}^1,T_{\partyA}^1)$};
    \node[sendop] (A_Send2) at (0,{\yz-0.6-\rowsep}) {$\omia.\send(\gamma_{\partyA}^1)$};
    \node[output, below=0.02cm of A_Send2] (A_Send2_Out) {$(\gamma_{\partyA}^2,T_{\partyA}^2)$};
    \node[recvop] (A_Recv2) at (0,{\yz-0.6-5.7*\rowsep}) {$\omia.\receive(\gamma_{\partyA}^2,T_{\partyB}^2)$};
    \node[output, below=0.02cm of A_Recv2] (A_Recv2_Out) {$(\gamma_{\partyA}^3,\encKey_{\partyA}^2,\decKey_{\partyA}^1)$};

    \node[recvop] (B_Recv2) at (\colsep,{\yz-0.6-2*\rowsep}) {$\omia.\receive(\gamma_{\partyB}^0,T_{\partyA}^2)$};
    \node[output, below=0.02cm of B_Recv2] (B_Recv2_Out) {$(\gamma_{\partyB}^1,\encKey_{\partyB}^0,\decKey_{\partyB}^1)$};
    \node[sendop] (B_Send1) at (\colsep,{\yz-0.6-3*\rowsep}) {$\omia.\send(\gamma_{\partyB}^1)$};
    \node[output, below=0.02cm of B_Send1] (B_Send1_Out) {$(\gamma_{\partyB}^2,T_{\partyB}^1)$};
    \node[recvop] (B_Recv1) at (\colsep,{\yz-0.6-4*\rowsep}) {$\omia.\receive(\gamma_{\partyB}^2,T_{\partyA}^1)$};
    \node[output, below=0.02cm of B_Recv1] (B_Recv1_Out) {$(\gamma_{\partyB}^3,\encKey_{\partyB}^0,\decKey_{\partyB}^2)$};
    \node[sendop] (B_Send2) at (\colsep,{\yz-0.6-5*\rowsep}) {$\omia.\send(\gamma_{\partyB}^3)$};
    \node[output, below=0.02cm of B_Send2] (B_Send2_Out) {$(\gamma_{\partyB}^4,T_{\partyB}^2)$};

    \draw[flow] (A_Init_Out) -- (A_Send1);
    \draw[flow] (A_Send1_Out) -- (A_Send2);
    \draw[flow] (A_Send2_Out) -- (A_Recv2);
    \draw[flow] (B_Init_Out) -- (B_Recv2);
    \draw[flow] (B_Recv2_Out) -- (B_Send1);
    \draw[flow] (B_Send1_Out) -- (B_Recv1);
    \draw[flow] (B_Recv1_Out) -- (B_Send2);

    \node[num, left=2pt of A_Send1] {1};
    \node[num, left=2pt of A_Send2] {2};
    \node[num, right=2pt of B_Recv2] {3};
    \node[num, right=2pt of B_Send1] {4};
    \node[num, right=2pt of B_Recv1] {5};
    \node[num, right=2pt of B_Send2] {6};
    \node[num, left=2pt of A_Recv2] {7};

    \draw[msgA, name path=a1] (A_Send1.east) to[out=0, in=180, looseness=1.15]
      node[pos=0.1, anchor=south west, lbl] {$m_{\partyA}^1=(s_{\partyA}^1,0,[],0)$}
      (B_Recv1.west);
    \draw[msgA, name path=a2] (A_Send2.east) to[out=0, in=180, looseness=0.85]
      node[pos=1, anchor=east, lbl, xshift=-48pt] {$m_{\partyA}^2=(s_{\partyA}^2,1,[],0)$}
      (B_Recv2.west);
    \path[name intersections={of=a1 and a2, by=X}];
    \draw[black, line width=0.5pt, fill=white] (X) circle (0.07);

    \coordinate (Lost) at ({\colsep/2-0.85},{\yz-0.6-3.6*\rowsep});
    \draw[line width=0.7pt, dashed] (B_Send1.west) to[out=180, in=35, looseness=0.9]
      node[pos=0.97, anchor=south east, lbl, xshift=-1pt] {$m_{\partyB}^1=(s_{\partyB}^1,0,[1],0)$}
      (Lost);
    \draw[line width=1.3pt] ($(Lost)+(-0.11,-0.11)$) -- ($(Lost)+(0.11,0.11)$)
                            ($(Lost)+(-0.11,0.11)$) -- ($(Lost)+(0.11,-0.11)$);
    \node[note, anchor=north] at ($(Lost)+(0,-0.13)$) {lost};

    \draw[msgB] (B_Send2.west) to[out=180, in=0, looseness=0.9]
      node[pos=0.5, anchor=south east, lbl, align=right, yshift=1pt] {$m_{\partyB}^2=(s_{\partyB}^2,1,[1,0],0)$}
      (A_Recv2.east);

    \input{sections/diagrams/kdf_styles}
    \begin{scope}[yshift={(\yz-6.6*\rowsep-0.77)*1cm},
                  derive/.style={-{Stealth[length=4pt]},line width=0.5pt}]
      \draw[black!30] (-1.15,0.27) -- (6.35,0.27);
      \foreach \epoch/\x in {0/-0.4,1/2.6,2/5.6}{
        \node[key,draw=black!70,fill=black!5,minimum width=1.32cm,
              minimum height=0.47cm] (K\epoch) at (\x,-0.71)
          {$\encKey_{\partyA}^{\epoch}=\decKey_{\partyB}^{\epoch}$};
      }
      \foreach \prev/\next/\x/\msgno in {0/1/1.1/2,1/2/4.1/1}{
        \node[kdf] (F\next) at (\x,-0.71) {KDF};
        \node[inner sep=1pt] (S\next) at (\x,0) {$s_{\partyA}^{\msgno}$};
        \draw[derive] (S\next.south) -- (F\next.north);
        \draw[derive] (K\prev) -- (F\next);
        \draw[derive] (F\next) -- (K\next);
      }
    \end{scope}

    \begin{scope}[yshift={(\yz-6.6*\rowsep-2.14)*1cm}]
      \draw[msgA] (-1.1,0) -- (-0.45,0);  \node[anchor=west, font=\tiny] at (-0.4,0) {$\partyA \to \partyB$};
      \draw[msgB] (0.6,0) -- (1.25,0);    \node[anchor=west, font=\tiny] at (1.3,0) {$\partyB \to \partyA$};
      \node[sendop, minimum width=0.45cm, minimum height=0.22cm] at (2.55,0) {};
      \node[anchor=west, font=\tiny] at (2.8,0) {send};
      \node[recvop, minimum width=0.45cm, minimum height=0.22cm] at (3.7,0) {};
      \node[anchor=west, font=\tiny] at (3.95,0) {receive};
      \node[num] at (5.05,0) {$n$};
      \node[anchor=west, font=\tiny] at (5.2,0) {event order};
    \end{scope}
\end{tikzpicture}

%% file: sections/diagrams/protocol.tex
\begin{figure*}[htbp]
    \centering
    \begin{pchstack}[center, space=0.8em]
    \begin{pcvstack}[space=.5em]
        \procedure{$\omia.\init(k, \role \in \{0, 1\}, W)$} {
            \pcln k_{\text{tx}} \gets \kdf(k, \role) \\
            \pcln k_{\text{rx}} \gets \kdf(k, 1 - \role) \\
            \pcln (\gamma.\role, \gamma.\encKey, \gamma.\encKeyId) \gets (\role, k_{\text{tx}}, 0) \\    
            \pcln (\gamma.\decKey, \gamma.\decKeyId) \gets (k_{\text{rx}}, 0) \\
            \pcln \gamma.\decKeyMap \gets \{0: k_{\text{rx}}\} \\
            \pcln \gamma.\decKeyLedger \gets [] \\
            \pcln \gamma.\skipN \gets 0 \\
            \pcln \gamma.\pid \gets 0 \\
            \pcln (\gamma.\nonceDict, \gamma.\mathcal{R}) \gets (\{\}, \emptyset) \\
            \pcln (\gamma.W, \gamma.h, \gamma.\ell) \gets (W, -1, 0) \\
            \pcln \pcreturn \gamma
        }
        \procedure{$\omia.\send(\gamma)$} {
            \pcln s \sample \bin^\secpar \pccomment{Sample an ephemeral secret} \\
            \pcln \gamma.\nonceDict[\gamma.\pid] \gets s \\
            \pcln m \gets (s , \gamma.\pid, \gamma.\decKeyLedger, \gamma.\skipN) \\
            \pcln c \gets \enc(\gamma.\encKey, (\gamma.\role, \gamma.\encKeyId), m) \\
            \pcln \gamma.\pid \gets \gamma.\pid + 1 \\
            \pcln T \gets (c, \gamma.\encKeyId) \\
            \pcln \pcreturn (\gamma, T)
        }
    \end{pcvstack}
    \begin{pcvstack}[space=1.5em]
        \procedure{$\omia.\receive(\gamma, T=(c, \keyId))$} {
            \pcln \pcif{\keyId \notin \gamma.\decKeyMap} \pcreturn (\gamma, \perp, \perp) \\
            \pcln k \gets \gamma.\decKeyMap[\keyId] \\
            \pcln m \gets \dec(k, (1 - \gamma.\role, \keyId), c) \\
            \pcln \pcif{m = \perp \lor m.\pid < \gamma.\ell \lor m.\pid \in \gamma.\mathcal{R}} \\
                \pcln \t \pcreturn (\gamma, \perp, \perp) \pccomment{Reject packet} \\
            \pcln \pcif{m.\skipN + |m.\text{hist}| > \gamma.\encKeyId} \\
                \pcln \t \skipp \gets \gamma.\encKeyId - m.\skipN \\
                \pcln \t \pcif{\skipp < 0} \\
                    \pcln \t \t \pcreturn (\gamma, \perp, \perp) \\
                \pcln \t X \gets m.\text{hist}[\skipp:] \\
                \pcln \t \pcif{|\mathsf{set}(X)| \neq |X| \lor \mathsf{set}(X) \not\subseteq \mathsf{dom}(\gamma.\nonceDict)} \\
                    \pcln \t \t \pcreturn (\gamma, \perp, \perp) \pccomment{Reject malformed history} \\
                \pcln \t \pcfor{\pid: X} \\
                    \pcln \t \t \updateEncKey(\gamma, \pid) \\ 
            \pcln \updateDecKey(\gamma, m.s, m.\pid) \\
            \pcln \pcif{\keyId > \gamma.\skipN} \\
                \pcln \t start \gets \keyId - \gamma.\skipN \\
                \pcln \t \gamma.\decKeyLedger \gets \gamma.\decKeyLedger[start:] \\
                \pcln \t \gamma.\skipN \gets \keyId \\
            \pcln \pcreturn (\gamma, \gamma.\encKey, \gamma.\decKey)
        }
    \end{pcvstack}
    \begin{pcvstack}[space=.5em]
        \procedure{$\updateDecKey(\gamma, s, \pid)$} {
            \pcln \gamma.\decKey \gets \kdf(\gamma.\decKey, s) \\
            \pcln \gamma.\decKeyId \gets \gamma.\decKeyId + 1 \\
            \pcln \gamma.\decKeyMap[\gamma.\decKeyId] \gets \gamma.\decKey \\
            \pcln \gamma.\decKeyLedger \gets \gamma.\decKeyLedger \concat \pid \\
            \pcln \gamma.h \gets \max(\gamma.h, \pid) \\
            \pcln \pcif{\gamma.W > 0} \\
            \pcln \t \gamma.\ell \gets \max(0, \gamma.h - \gamma.W + 1) \\
            \pcln \gamma.\mathcal{R} \gets \{i \in \gamma.\mathcal{R} \cup \{\pid\} : i \ge \gamma.\ell\} \\
            \pcln \pcreturn
        }
        \procedure{$\updateEncKey(\gamma, \pid)$} {
            \pcln s \gets \gamma.\nonceDict[\pid] \\
            \pcln \gamma.\nonceDict[\pid] \gets \perp \\
            \pcln \gamma.\encKey \gets \kdf(\gamma.\encKey, s) \\
            \pcln \gamma.\encKeyId \gets \gamma.\encKeyId+1 \\
            \pcln \pcreturn
        }
    \end{pcvstack}
    \end{pchstack}
    \caption{The \protocolname protocol. Each endpoint is initialized with $\omia.\init$. Key update messages are generated via $\omia.\send$ and processed using $\omia.\receive$.}
    \label{fig:cmrt_protocol}
\end{figure*}

%% file: sections/formal-verification.tex
\section{Formal Analysis}\label{sec:formal}

In this section, we provide how we formally analyzed \protocolname{}'s design as presented in the previous section.
We formally anylze two aspects of \protocolname{}: correctness and security.
Whereas we only consider arbitrary message loss, reordering, and repeated delivery for correctness, we consider an active network adversary in our security analysis, which we only limit by the hidden delivery assumption (see Sec.~\ref{sec:cka}).

To analyze \protocolname{}'s correctness, we implement the protocol in Lean 4 \cite{Lean4}, an interactive theorem prover and functional programming language.
Our definitions capture that
\begin{enumerate*}[label=(\roman*)]
    \item at each step of an execution, each clients' sending (encryption) key is available to their peer as a receiving (decryption) key, and that
    \item \protocolname{}'s keys continuously evolve by providing precise bounds on how many keys each participant will have derived at any given time.
\end{enumerate*}

We analyze \protocolname{}'s security using the Tamarin prover \cite{hutchison_tamarin_2013}, a state-of-the-art protocol verifier that operates in the symbolic model.
In our analysis, we show that \protocolname{} provides both key secrecy and message authentication, which we formalize as non-injective agreement property \cite{lowe1997hierarchy}.

\input{sections/correctness}
\input{sections/security}

%% file: sections/correctness.tex
\subsection{Correctness}
\label{sec:correctness}

To analyze its correctness, we implemented \protocolname{} in Lean 4 \cite{Lean4} exactly as depicted in Figure~\ref{fig:cmrt_protocol}, parametrized in a security parameter $\lambda$, a generic cipher suite, of which we only assume correctness, and an infinite sequence of random values.

\newcommand{\bits}{\ensuremath{\mathbb{B}}}
\newcommand{\nats}{\ensuremath{\mathbb{N}}}
\newcommand{\KDF}{\ensuremath{\mathrm{KDF}}}
\newcommand{\Enc}{\ensuremath{\mathrm{Enc}}}
\newcommand{\Dec}{\ensuremath{\mathrm{Dec}}}
\newcommand{\Rand}{\ensuremath{\mathrm{Rand}}}

Concretely, the sequence of random values is as a function $\Rand : \nats \to \bits^\lambda$, where $\bits = \{ 0, 1 \}$ is the set of bits, and protocol clients sample new random values by calling this function with a counter value that they increase after each call.

A cipher suite consists of the three functions:
\begin{itemize}
    \item $\KDF : \bits^\lambda \times \bits^\lambda \to \bits^\lambda$,
    \item $\Enc : \bits^* \times \bits^* \times \bits^\lambda \to \bits^*$, and
    \item $\Dec : \bits^* \times \bits^* \times \bits^\lambda \to \bits^*$.
\end{itemize}

In our proofs, we consider an arbitrary cipher suite and randomness function, and only assume correctness of the cipher suite, which we formalize as:
\[
    \forall m, d \in \bits^*, k \in \bits^\lambda. \Dec(\Enc(m, d, k), d, k) = m.
\]

Consequently, the first argument of the $\Enc$/$\Dec$ functions corresponds to the plain- and ciphertexts, the second to associated data, and the third to the encryption key.

\subsubsection{Formalization and Proofs}
\label{sec:correctness-formal}

\newcommand{\steps}{\mathcal{S}}
\newcommand{\ops}{\mathcal{O}}
\newcommand{\noop}{\mathrm{noop}}
\newcommand{\snd}{\mathrm{snd}}
\newcommand{\rcv}{\mathrm{rcv}}

We next introduce our definitions for \protocolname{}'s correctness guarantees, which we correspondingly formalized and proved in Lean 4.
Concretely, we define \protocolname{}'s correctness guarantees with respect to a notion of an \emph{execution}.
Let $ \ops = \{ \noop, \snd(m), \rcv(m) \mid m \in \bits^\lambda \}$ be a set of \emph{operations}.
Let $\Gamma$ be the set of all OMIA states.
A \emph{step} is a tuple in $\steps = \ops \times \Gamma$.
An execution $\pi$ is a pair of step sequences, i.e., $\pi \in \steps^n \times \steps^n$, $n \in \nats$.
We only consider \emph{well-formed} executions, which means:
\begin{itemize}
    \item Both initial states (each sequences' first element) correspond to the operation $\noop$ and to the output of $\omia.\init$.
    \item For every receive event in one of the sequences, there is a previous corresponding send event in the other sequence.
    \item Each state transition is valid, i.e., the OMIA state corresponding to a send event is the state after $\omia.\send$, and the state corresponding to a receive event is the state after $\omia.\receive$.
\end{itemize}

Following Lean syntax, we will write $.1$ and $.2$ to index a tuple's first and second element respectively.
For example, $(3, 4).2 = 4$.
We homomorphically extend $.1$ and $.2$ to sequences so that, e.g., $[(3, 4)].2 = [4]$.
To aid readability, we write $\gamma(s)$ for $s.2$, $s \in \steps$, i.e., for a step $s$'s associated \protocolname{} state.

Observe that the definition of well-formed executions permits for arbitrary message loss, reordering, and that messages may be delivered multiple times.
The only restriction on receive events is that they are preceded by \emph{some} send event, and we assume no order of delivery.
Moreover, a send event does not imply that there is a corresponding receive event.

\paragraph{Correctness}
We formalize correctness (see Sec.~\ref{sec:correctness-req}) with respect to arbitrary executions $\pi$, security parameters, cipher suites, and randomness functions per client.
Intuitively, correctness captures that one client's sending key is always available to their peer as a receiving key.
Formally, we define correctness as:
\begin{multline*}
  \forall (s_0, s_1) \in \pi. (\gamma(s_0).\encKeyId, \gamma(s_0).\encKey) \in \gamma(s_1).\decKeyMap \\
    \land (\gamma(s_1).\encKeyId, \gamma(s_1).\encKey) \in \gamma(s_0).\decKeyMap
\end{multline*}

\paragraph{Continuous Evolution}

To show OMIA's continuous evolution guarantees, we provide precise bounds on how many keys each participant will derive.
Our bounds apply only, though, as long as there are no $\KDF$ collisions, which we account for in our definitions.

For sending keys, we show that at every step in which a peer receives a message $m$, they will have derived as many sending keys as their peer received messages prior to sending $m$; while assuming sequential message delivery.
Without assuming sequential delivery, the number of received messages is ``only'' a lower bound to the number of derived send keys.
To understand why this is the case, consider that one peer first send a message $m_0$, then received some, then sent a message $m_1$.
If their peer now first received message $m_1$ and then message $m_0$, the sending key upon receiving message $m_0$ will have already been advanced, and not advanced further.
Thus, the number of sending keys derived when receiving $m_0$ will be higher than the messages received before sending $m_0$.

\newcommand{\sndKeys}{\ensuremath{\mathrm{SendKeys}}}
\newcommand{\rcvEvents}{\ensuremath{\mathrm{ReceiveEvents}}}
\newcommand{\collision}{\ensuremath{\mathrm{Collision}}}

We formalize this intuition using the functions $\sndKeys(\dots)$ and $\rcvEvents(\dots)$, which count the number of derived sending keys or receive events occurring in a step sequence.
The predicate $\collision(\dots)$ captures whether a $\KDF$ collision occurred in the states of a step sequence.
We can formalize the bound on derived send keys then as:
\begin{multline*}
    \forall i, j \in \nats, m \in \bits^*. (\snd(m), \_) = \pi[i].1 \land (\rcv(m), \_) = \pi[j].2 \\
    \implies \sndKeys(\pi[:j].2) \geq \rcvEvents(\pi[:i].1) + 1 \\ \lor \mathrm{Collision}(\pi[:j].2)
\end{multline*}

The $+ 1$ accounts for the initial key.
When assuming sequential delivery, one can replace $\geq$ with $=$ above.
Note that the bound applies symmetrically to each peer, i.e., one can invert the choices of peers above by replacing $.1$ with $.2$ and vice versa.

\newcommand{\rcvKeys}{\ensuremath{\mathrm{ReceiveKeys}}}

The bound on derived receiving keys is much simpler.
Namely, in a non-empty execution, each peer will derive exactly as many receiving keys as there are receive events.
Let $\rcvKeys$ denote the number of derived receiving keys in a step sequence.
Then:
\[
    \rcvKeys(\pi.1) = \rcvEvents(\pi.1) + 1
\]

Again, $+ 1$ accounts for the initial key, and the same bound applies symmetrically to both peers, i.e., $.1$ can be replaced with $.2$.

%% file: sections/security.tex
\subsection{Security Analysis}
\label{sec:security-analysis}

In this section, we show how \protocolname satisfies key secrecy and authentication while considering active interference and state exposure using the Tamarin prover~\cite{hutchison_tamarin_2013}.
We first provide a brief background on Tamarin, then explain our model of \protocolname{}, and finally how we formalized \protocolname{}'s security guarantees.

\subsubsection{The Tamarin Prover}
\label{sec:tamarin-bg}

Tamarin is a symbolic protocol verifier~\cite{hutchison_tamarin_2013}.
It was used to analyze TLS~1.3~\cite{cremers_comprehensive_2017},
5G AKA~\cite{basin2018formal}, EMV~\cite{basin2021emv}, and
iMessage PQ3~\cite{linker2025pq3}.
Tamarin analyzes a protocol with respect to an active network adversary that can read, intercept, drop, and inject arbitrary messages.
Tamarin operates in the so-called \emph{symbolic model}, in which cryptography is modeled by a term algebra.
An \emph{equational theory} models the concrete cryptography used by a protocol and includes functions, which model cryptographic operations, and equations, which model the relation between these operations.
For example, Tamarin provides a built-in model of symmetric encryption with the two functions \texttt{senc} and \texttt{sdec} and the equation \texttt{sdec(senc(m, k), k) = m}, which models that the attacker can learn the plaintext \texttt{m} of a ciphertext \texttt{senc(m, k)} when they decrypt it under the correct key \texttt{k}.

Next to an equational theory, a Tamarin protocol model also includes a set of \emph{multiset rewriting rules}, which model the protocol under analysis as a state transition system.
A multiset is a set that allows repetition of its elements, and multiset rewriting rules modify a global state of \emph{facts} (similar to predicates), which model partial state, e.g., which participant uses which key, and which messages were exchanged.
An application of a rule removes some facts from and adds some new facts to the global state.
A protocol model admits a non-deterministic state transition system, which in turn admits a set of traces.

Security properties in Tamarin are interpreted with respect to this set of traces.
They are formalized in first-order logic and can refer to \emph{action facts}, which label state transition in the protocol model.
One can refer to adversary knowledge using the built-in action fact $K(t)$, which means that the adversary knows the term $t$.
Properties can refer to time by using timepoint variables, which are prefixed with $\#$.
For example, $K(t) @ \#x$ means that the adversary knows the term $t$ at timepoint $\#x$.

The symbolic model abstracts cryptography to some extent, e.g., it disregards the length of messages, padding, and many other details.
For that reason, the symbolic model is sometimes said to make the \emph{perfect cryptography assumption}.
The symbolic model, however, has the upside that it facilitates automation and thus typically allows one to consider larger systems than in other proof frameworks.
We chose the Tamarin and symbolic model for our analysis as it allows us to focus on the key points of uncertainty in \protocolname, namely, whether its state management, which supports dropped and out-of-order packets, is indeed secure against an active adversary under the hidden delivery assumption.

\subsubsection{Protocol Model}
\label{sec:protocol-model}

\begin{table}[t]
    \centering
    \footnotesize
    \caption{Action facts used in our symbolic model.}
    \label{tab:action-facts}
    \begin{tabularx}{\columnwidth}{@{}p{0.35\columnwidth}X@{}}
        \toprule
        \textbf{Action fact} & \textbf{Description} \\
        \midrule

        $\evtHiddenSend(\partyA,s_m,\pid_m)$ & $\partyA$ sends message $m$ without the adversary observing or manipulating its transmission. \\

        $\evtRecvSecret(\partyB,s_m)$ & $\partyB$ receives a message containing secret $s_m$. \\

        $\evtAck(\partyA,\pid_m)$ & $\partyA$ receives an acknowledgment for message $m$. \\

        \midrule

        $\evtSendKey(\partyA,i,k)$ & $\partyA$ derives sending key $k$ with identifier $i$. \\

        $\evtRecvKey(\partyB,i,k)$ & $\partyB$ derives receiving key $k$ with identifier $i$. \\

        \midrule

        $\evtSend(\partyA,m,k)$ & $\partyA$ sends message $m$ under key $k$. \\

        $\evtRecv(\partyB,m,k)$ & $\partyB$ accepts message $m$ under key $k$. \\

        \midrule

        $\evtLeakKey(k)$ & Key $k$ is leaked to the adversary. \\

        $\evtLeakSecret(\partyA,\pid_m,s_m)$ & Secret $s_m$ retained by $\partyA$ for message $m$ is leaked to the adversary. \\

        $\evtKnow(x)$ & The adversary knows term $x$. \\

        \bottomrule
    \end{tabularx}
\end{table}

Our protocol model captures \protocolname in almost all of its complexity, as defined in~\cref{fig:cmrt_protocol}, and it supports arbitrarily many parallel sessions, participants, and session lengths.
In particular, analyzing a protocol model that considers arbitrary lengths of sessions, i.e., arbitrary numbers of key updates, proved to be challenging and required us to state several auxiliary, inductive invariants.
The only abstraction that we make is that we do not model \protocolname's ledger trimming, i.e. $\skipN$ is always 0 and never updated.
We chose this model as ledger trimming is not a security but an efficiency feature.
The adversary can send arbitrary ledgers anyway once they manage to intercept communication, and ledger trimming would further complicate our already challenging protocol model by adding another loop to honest client behavior.

In our protocol model, we allow the adversary to compromise any protocol participant at any time, which our security guarantees will account for.
This allows us to capture \protocolname{}'s forward secrecy and post-compromise security guarantees, as we will be able to precisely state which keys must \emph{not} be revealed to the adversary in order for key secrecy to hold.


\paragraph{Modeling communication.}
In Tamarin, sending and receiving messages is modeled with the two built-in facts \textsf{Out} and \textsf{In}.
Both facts send and receive messages over a fully insecure network, controlled by an active network adversary.

To model hidden delivery, we use two custom facts for sending and receiving messages, \textsf{Send} and \textsf{Recv}.
State transition rules non-deterministically choose between sending and receiving a message over the insecure network or over a secure channel, modeling that the adversary either is able to intercept the packet or missed the respective message.
We annotate the case that a message is sent securely, i.e., such that the adversary missed it, with the $\evtHiddenSend$ fact.
When formalizing \protocolname's security guarantees, we will use that fact to precisely state which messages the adversary must miss for \protocolname to provide security.

\paragraph{Modeling cryptography.}
We model the authenticated encryption used by \protocolname using Tamarin's built-in model of symmetric cryptography (see~\cref{sec:tamarin-bg}).
We model the key derivation function as \texttt{kdf(k,s)} where the adversary can only construct \texttt{kdf(k,s)} with knowledge of both \texttt{k} and \texttt{s}.
This can be interpreted as a model of the dual-PRF property~\cite{bellare_new_2015}.

\paragraph{Key leakage.}
Our protocol model allows the adversary to participate in the protocol and to compromise the full state of any client.
For each type of key material, our model includes state transition rules that reveal the respective key material to the adversary, annotated with the action facts $\evtLeakKey$ and $\evtLeakSecret$ so that we can reason about compromise in our formalized security properties.
Effectively, our model allows the adversary to access any key unless a security property explicitly forbids it.

\paragraph{Action facts}
\cref{tab:action-facts} summarizes the action facts used to formalize key secrecy and key agreement.
To distinguish concurrent protocol executions, $\partyA$ and $\partyB$ denote the respective session instances of the two endpoints in the Tamarin model.
As in the preceding analysis, $m$ denotes a message, $\pid_m$ its identifier, and $s_m$ its fresh secret.
We use $i$ to denote a key identifier and $k$ to denote the corresponding key.
The variables $p$ and $s$ are independently quantified message identifiers and secrets in the formal lemmas.

The action facts record the information relevant to the respective security properties.
In particular, the Tamarin representations of $\evtSend$ and $\evtHiddenSend$ record the encryption key or the fresh secret and message identifier, respectively, instead of explicitly recording the intended receiver.

\subsubsection{Key Secrecy}
\label{sec:security-secrecy}

\input{sections/diagrams/key_secrecy}

Our formalization of key secrecy, which we provide in \Cref{fig:key-secrecy}, captures that a sending key $k$ established with \protocolname{} cannot be learned by the adversary (line~\ref{ln:k-key} in \Cref{fig:key-secrecy}), provided that all the following holds:
\begin{enumerate*}[label=(\roman*)]
    \item some secret $s$ was sent securely to the peer (modelling hidden delivery), later acknowledged by some message (line~\ref{ln:hidden-send}),
    \item $k$ was derived after the acknowledgment was processed (line~\ref{ln:k-deriv} and following), and
    \item no key derived after the receiving an acknowledgment and before deriving $k$ was revealed to the adversary (line~\ref{ln:intermediate-reveal}).
\end{enumerate*}

Note that acknowledgment of $s$ does not depend on the delivery of a particular message.
Any message that $A$ receives after their peer received $s$ will acknowledge $s$, which is implied by our formalization of continuous evolution (see \Cref{sec:correctness-formal}).
Thus, the adversary can only block the inclusion of $s$ after a hidden delivery when they block all subsequent communication.

\begin{figure}[t]
    \centering
    \begin{pcvstack}
        \setcounter{pclinenumber}{0}
        \pcln $\forall \partyA,s,p,i,k,\#h,\#a,\#d.$ \\
        \pcln $\quad \evtHiddenSend(\partyA,s,p)@\#h \land \evtAck(\partyA,p)@\#a$ \\ \label{ln:hidden-send}
        \pcln $\quad \land \evtSendKey(\partyA,i,k)@\#d$ \\ \label{ln:k-deriv}
        \pcln $\quad \land (\#a \le \#d)$ \\
        \pcln $\implies \bigl( \neg \exists \#t. \evtKnow(k)@\#t \bigr)$ \\ \label{ln:k-key}
        \pcln $\lor \bigl(\exists i',k',\#d',\#\ell.$ \\ \label{ln:intermediate-reveal}
        \pcln $\quad \evtSendKey(\partyA,i',k')@\#d' \land \evtLeakKey(k')@\#\ell$ \\
        \pcln $\quad \land (\#a \le \#d' \le \#d)\bigr)$
    \end{pcvstack}
    \caption{Key secrecy lemma. Adversarial knowledge of a sending key derived at or after the acknowledgment of an unobserved message implies an exposure of relevant key material.}
    \label{fig:key-secrecy}
\end{figure}

\paragraph{Forward Secrecy and Post-Compromise Security}
Observe that our formalization of key secrecy implicitly captures forward secrecy and post-compromise security.
This is because the property does not restrict the exposure of keys derived before an acknowledgment of the unobserved message or the exposure of keys derived after the property's targeted key $k$.

The former allows the sender to establish secret key material despite earlier key exposures, including exposure of the initial key.
The latter ensures that exposing subsequently derived keys does not compromise the secrecy of a previously established key, provided that the key itself, the relevant intermediate keys, and the secret of the unobserved message are not exposed.

Importantly, the lemma does not require subsequent transmissions to remain unobserved by the adversary.
Once an unobserved message has been acknowledged, the adversary may gain complete visibility of the network, but this would not allow them to learn the resulting sending keys, unless relevant key material is exposed.


\subsubsection{Agreement}
\label{sec:security-key-agreement}
\label{sec:tamarin-security-properties}

Key secrecy ensures that established keys remain unknown to the adversary.
We additionally show that keys can be used for authentic communication between the two endpoints.
We state an agreement property from the receiver's perspective, following Lowe's notion of non-injective agreement~\cite{lowe1997hierarchy}, and we provide our formalization in \Cref{fig:authentication}.

Our agreement property captures that after any message  received by $\partyB$ and encrypted under a key $k$ (line~\ref{ln:receive-message} in \Cref{fig:authentication}) must have been sent by their peer $\partyA$ (line~\ref{ln:implies-send}) as long as
\begin{enumerate*}[label=(\roman*)]
    \item key $k$ was derived including a secret $s$ from a hidden transmission (lines~\ref{ln:hidden-receive-1}-\ref{ln:receive-key}), and
    \item no key derived between the receipt of $s$ and the derivation of $k$ was revealed to the adversary (lines~\ref{ln:intermediate-reveal-auth}ff.).
\end{enumerate*}

Similarly to key secrecy, the agreement property does not require subsequent messages to remain unobserved by the adversary.
The adversary may continue to observe, delay, drop, inject, and modify messages, but cannot forge messages that are accepted under the established keys without obtaining relevant key material.

\begin{figure}[t]
    \centering
    \begin{pcvstack}
        \setcounter{pclinenumber}{0}
        \pcln $\forall \partyA,\partyB,s,p,m,i,k,\#h,\#r,\#d,\#a.$ \\
        \pcln $\quad \evtHiddenSend(\partyA,s,p)@\#h$ \\ \label{ln:hidden-receive-1}
        \pcln $\quad \land \evtRecvSecret(\partyB,s)@\#r$ \\ \label{ln:hidden-receive-2}
        \pcln $\quad \land \evtRecvKey(\partyB,i,k)@\#d \land (\#r \le \#d)$ \\ \label{ln:receive-key}
        \pcln $\quad \land \evtRecv(\partyB,m,k)@\#a$ \\ \label{ln:receive-message}
        \pcln $\implies \bigl(\exists \#s.\ \evtSend(\partyA,m,k)@\#s \bigr)$ \\ \label{ln:implies-send}
        \pcln $\lor \bigl(\exists i',k',\#d',\#\ell.$ \\ \label{ln:intermediate-reveal-auth}
        \pcln $\quad \evtRecvKey(\partyB,i',k')@\#d' \land \evtLeakKey(k')@\#\ell$ \\
        \pcln $\quad \land (\#r \le \#d' \le \#d) \land (\#\ell \le \#a)\bigr)$ \\
    \end{pcvstack}
    \caption{Key agreement lemma. A message accepted under a receiving key derived at or after the reception of an unobserved secret corresponds to a transmission from the intended peer, unless relevant key material has been exposed.}
    \label{fig:authentication}
\end{figure}



%% file: sections/diagrams/key_secrecy.tex
\begin{figure}[t]
    \centering
    \small
    \vspace{1em}

    \begin{tikzpicture}
        \begin{scope}[xshift=0cm]
            \pattern[pattern=north east lines,pattern color=red] (0,0)--(0,-0.3)--(0.5,-0.3)--(0.5,0)--cycle;
            \node[anchor=west, font=\footnotesize] at (0.6,-0.15) {Compromised (leaked keys)};
        \end{scope}
        \begin{scope}[xshift=5cm]
            \pattern[pattern=north west lines,pattern color=green!75!black] (0,0)--(0,-0.3)--(0.5,-0.3)--(0.5,0)--cycle;
            \node[anchor=west, font=\footnotesize] at (0.6,-0.15) {Uncompromised};
        \end{scope}
    \end{tikzpicture}

    \begin{subfigure}{0.48\textwidth}
        \centering
        \begin{tikzpicture}[scale=0.85]
            \node[font=\footnotesize] at (-0.75,-2) {$A$};
            \node[font=\footnotesize] at (-0.75,-2.5) {Key};

            \pattern[pattern=north west lines,pattern color=green!75!black] (0.5,-2.75)--(0.5,-2.25)--(0,-2.25)--(0,-2.75)--cycle;
            \pattern[pattern=north east lines,pattern color=red] (0.5,-2.75)--(0.5,-2.25)--(2,-2.25)--(2,-2.75)--cycle;
            \pattern[pattern=north west lines,pattern color=green!75!black] (2,-2.75)--(2,-2.25)--(4,-2.25)--(4,-2.75)--cycle;
            \pattern[pattern=north east lines,pattern color=red] (4,-2.75)--(4,-2.25)--(6,-2.25)--(6,-2.75)--cycle;

            \draw[->] (-0.25,-2) -- (6.25,-2);

            \draw[fill] (0.75,-2) circle (1pt);
            \node[font=\scriptsize] at (0.75,-1.75) {$t_1$};
            \draw[fill] (4.75,-2) circle (1pt);
            \node[font=\scriptsize] at (4.75,-1.75) {$t_2$};

            \draw[->] (-0.25,-2.25) -- (6.25,-2.25);
            \draw[->] (-0.25,-2.75) -- (6.25,-2.75);

            \foreach \x in {0,...,12} {
                \draw (\x*0.5,-2.75) -- (\x*0.5,-2.25);
            }

            \draw[-latex] (1.25,-2) -- (1.25,0) node[pos=0.7,right,font=\scriptsize] {$\evtHiddenSend(m)$};
            \draw[-latex] (2,-1) -- (2,-2) node[midway,right,font=\scriptsize] {$\evtAck(m)$};

            \node[font=\scriptsize] at (0.75,-3.2) {$\evtLeakKey@t_1$};
            \draw[->] (0.75,-3.1) -- (0.75,-2.75);

            \node[font=\scriptsize] at (4.25,-3.2) {$\evtLeakKey@t_2$};
            \draw[->] (4.25,-3.1) -- (4.25,-2.75);

            \node[font=\scriptsize] at (2.25,-2.5) {$k_i$};
            \node[font=\scriptsize] at (3.25,-2.5) {$k_j$};
            \node[font=\scriptsize] at (5.25,-2.5) {$k_{j'}$};
        \end{tikzpicture}
        \caption{Assuming the unobserved secret is not leaked, key $k_j$ remains secret since no keys derived between $k_i$ and $k_j$ are leaked. The secrecy of $k_{j'}$, however, is no longer guaranteed due to a key exposure between $k_i$ and $k_{j'}$.}
    \end{subfigure}
    \hfill
    \begin{subfigure}{0.48\textwidth}
        \centering
        \begin{tikzpicture}[scale=0.85]
            \node[font=\footnotesize] at (-0.75,0) {$B$};
            \node[font=\footnotesize] at (-0.75,-2) {$A$};
            \node[font=\footnotesize] at (-1.25,-2.5) {Peer Key};

            \draw[->] (-0.25,0) -- (6.25,0);
            \draw[->] (-0.25,-2) -- (6.25,-2);

            \draw[-latex] (1,0) -- (1,-2) node[midway,right,font=\scriptsize] {$\evtHiddenSend$};

            \node[font=\scriptsize] at (1.25,-2.5) {$k_i$};
            \node[font=\scriptsize] at (2.25,-2.5) {$k_j$};

            \pattern[pattern=north east lines,pattern color=red] (0,-2.75)--(0,-2.25)--(1,-2.25)--(1,-2.75)--cycle;
            \pattern[pattern=north west lines,pattern color=green!75!black] (1,-2.75)--(1,-2.25)--(4,-2.25)--(4,-2.75)--cycle;

            \draw[->] (-0.25,-2.25) -- (6.25,-2.25);
            \draw[->] (-0.25,-2.75) -- (6.25,-2.75);

            \foreach \x in {0,...,12} {
                \draw (\x*0.5,-2.75) -- (\x*0.5,-2.25);
            }

            \draw[-latex] (4,-1.25) -- (4,-2);
            \node[anchor=west,font=\scriptsize] at (4,-1.75) {$\evtRecv(\mathsf{Enc}_{k_j}(T))$};

            \draw[-latex,dashed] (3.25,0) -- (3.25,-0.75);
            \node[anchor=west,font=\scriptsize] at (3.25,-0.375) {$\evtSend(\mathsf{Enc}_{k_j}(T))$};

            \draw[-latex] (5,-1.375) -- node[pos=0.45,above right,inner sep=0.5,font=\scriptsize] {$\exists$} (4.25,-0.75);
        \end{tikzpicture}
        \caption{When $A$ accepts a message encrypted under $k_j$, $B$ must have sent the message, provided that neither the keys derived between $k_i$ and $k_j$ nor the unobserved secret are leaked to the adversary.}
    \end{subfigure}

    \caption{Illustration of the key secrecy and key agreement lemmas. Event arguments are omitted where clear from the context.}
    \label{fig:lemma_illustration}
\end{figure}

%% file: sections/evaluation.tex
\section{Implementation and Evaluation}
\label{sec:evaluation}
We implement \protocolname and evaluate the computation and communication overhead.
We further demonstrate empirically that \protocolname maintains consistent directional keys under loss and reordering.


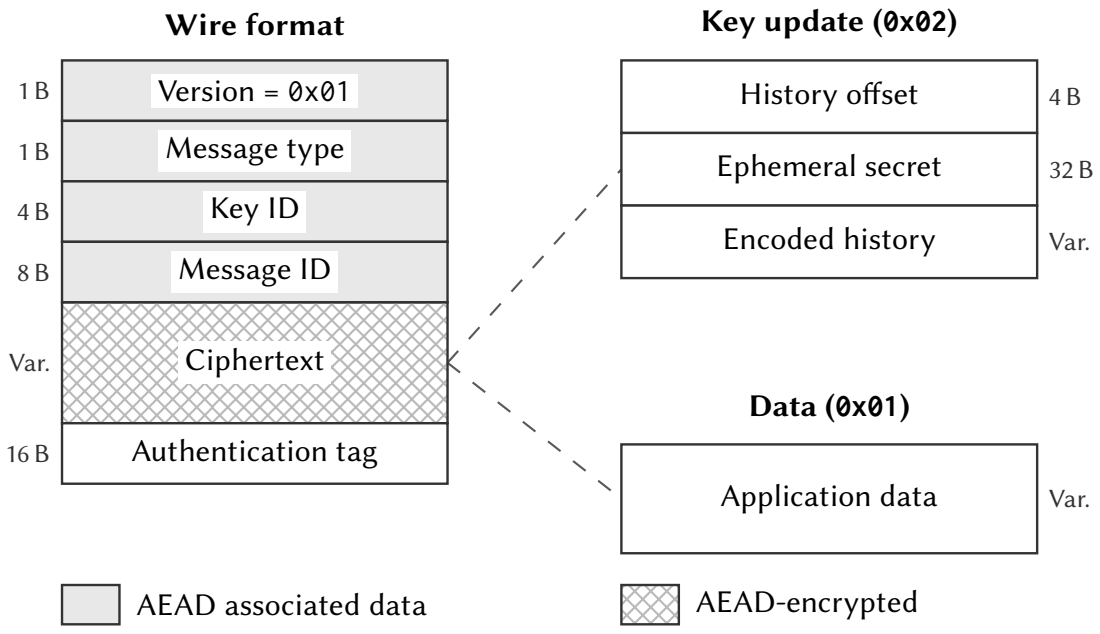
\begin{figure}[t]
  \centering
  \input{sections/diagrams/wire}
  \caption{Message formats of \protocolname.}
  \label{fig:packet-format}
\end{figure}

\subsection{Implementation}
\label{sec:implementation}

We implement a prototype of \protocolname in approximately 650 lines of Go~\cite{omia_artifact_go}.
The prototype supports two message types: \emph{key update messages}, which carry key-exchange payloads, and \emph{data messages}, which carry application data encrypted under \protocolname keys.
\Cref{fig:packet-format} illustrates the message format.

\paragraph{Cryptographic choices.}
Keys and secrets are each 32 bytes long, targeting 256-bit confidentiality.
We use HMAC-SHA-256 as the key derivation function, which satisfies the dual-PRF property for fixed-length inputs~\cite{handschuh_when_2023}.
We encrypt and authenticate payloads with ChaCha20-Poly1305, adding 28 bytes per packet (a 12-byte nonce and a 16-byte tag).

\paragraph{History encoding.}
We encode the first update identifier followed by the difference between each consecutive pair of identifiers.
By combining variable-length integers with ZigZag encoding, small differences require few bytes even when negative.
In our simulation, a history of 50 updates requires 51 bytes, saving 349 bytes (87\%) compared to storing all 50 identifiers as 64-bit integers.

\paragraph{Replay window.}
To reject duplicate or replayed key updates efficiently, the implementation maintains the sliding window of accepted update identifiers as a bitset.

\paragraph{State retention.}
We adopt a deadline-based retention policy in which the deadline reflects an upper bound on how long an adversary can violate the delivery-fairness assumption.
We configure the time-to-live above the round-trip time (e.g., 500~ms) and discard messages delayed beyond this window as lost.

\subsubsection{Evaluation Setup}

We benchmark our Go reference implementation on an Apple M4 using Go~1.24 with \texttt{GOMAXPROCS=1}.
Both endpoints execute within the same process, and timing measurements exclude network I/O, session setup, and concurrent application traffic.

\begin{figure}[t]
  \centering
  \begin{minipage}[t]{.49\columnwidth}
    \centering
    \includegraphics[width=\linewidth]{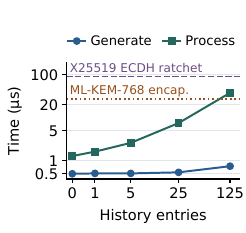}\par
    (a) Median update generation and processing times.
  \end{minipage}\hfill
  \begin{minipage}[t]{.49\columnwidth}
    \centering
    \includegraphics[width=\linewidth]{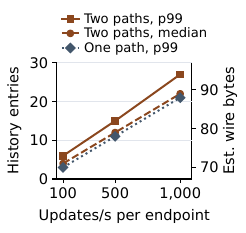}\par
    (b) History length and estimated wire size versus update rate.
  \end{minipage}
  \caption{Overhead of \protocolname. The wire-size scale assumes a two-byte first identifier and one-byte differences between subsequent identifiers.}
  \label{fig:ku-overhead}
\end{figure}

We measure the computation time required to generate and process a \protocolname key update across varying history lengths.
In the processing benchmark, every history entry acknowledges a new secret, so each message commits the entire backlog.
\Cref{fig:ku-overhead}(a) reports medians over seven runs, with 200,000 generation operations and 1,000 processing operations per run at each history length.

\subsubsection{Computational Overhead}

\protocolname incurs minimal computational overhead, sustaining 1,000 key updates per second per direction using less than 0.5\% of a single Apple M4 core across both endpoints.
Specifically, when endpoints alternate sending and immediately processing updates, generating and processing one update in each direction requires 4.62~$\mu$s (4.62~ms per second at 1,000 updates/s).

In isolation, generating a \protocolname update requires 0.50--0.75~$\mu$s.
Processing requires 1.64~$\mu$s for one newly acknowledged secret and 38.09~$\mu$s for 125 secrets, because each secret requires an HMAC-SHA-256 key derivation (0.25~$\mu$s per derivation).
For an update carrying a single-byte history entry (37-byte plaintext), ChaCha20-Poly1305 encryption and authenticated decryption each require 0.21~$\mu$s.

\subsubsection{Communication Overhead}

Both data and key update messages carry a 14-byte header and a 16-byte authentication tag.
A key update additionally carries 36 bytes for the history offset and ephemeral secret, plus the encoded update history (\cref{fig:packet-format}).
Consecutive identifiers after the first require one byte each, whereas the first identifier and larger gaps require additional bytes.

Because the history records accepted updates awaiting confirmation, its length scales with both the update arrival rate and the confirmation delay.
For example, if confirmation requires one 50~ms round trip, a rate of 1,000 updates/s per direction yields approximately 50 history entries.
With a three-byte first identifier and one-byte differences, each update totals 118 bytes, corresponding to 0.94~Mbit/s per direction before transport and network headers.

The cumulative history remains compact even across paths with heterogeneous delays, because cumulative acknowledgments arriving over faster paths confirm updates received over slower paths.
Feedback interruptions, in contrast, substantially increase the tail of the history-size distribution while leaving the median largely unaffected.
These findings indicate that history-retention policies should be dimensioned for prolonged feedback interruptions rather than path-delay heterogeneity alone.

%% file: sections/diagrams/wire.tex
\begingroup
\newcommand{\omiawirefield}[6]{%
  \path[#5] (#1,#3) rectangle (#2,#4);
  \node[fieldtext] at ({(#1+#2)/2},{(#3+#4)/2}) {#6};
}
\begin{tikzpicture}[
  font=\sffamily\scriptsize,
  field/.style={draw=black!80,line width=.45pt,fill=white},
  header/.style={field,fill=black!9},
  encrypted/.style={field,pattern=crosshatch,pattern color=black!27},
  fieldtext/.style={inner sep=1.2pt,align=center,fill=white},
  bytes/.style={font=\sffamily\tiny,text=black!80,inner sep=2pt},
  heading/.style={font=\sffamily\scriptsize\bfseries,inner sep=0pt},
  expansion/.style={dashed,draw=black!65,line width=.4pt}
]
  \def\wireL{0}
  \def\wireR{2.55}
  \def\plainL{3.70}
  \def\plainR{6.45}

  \node[heading] at ({(\wireL+\wireR)/2},.24) {Wire format};
  \node[heading] at ({(\plainL+\plainR)/2},.24) {Key update (\texttt{0x02})};
  \node[heading] at ({(\plainL+\plainR)/2},-2.30) {Data (\texttt{0x01})};

  \draw[expansion] (\wireR,-2.00) -- (\plainL,-.72);
  \draw[expansion] (\wireR,-2.00) -- (\plainL,-2.90);

  \omiawirefield{\wireL}{\wireR}{0}{-.40}{header}{Version = \texttt{0x01}}
  \omiawirefield{\wireL}{\wireR}{-.40}{-.80}{header}{Message type}
  \omiawirefield{\wireL}{\wireR}{-.80}{-1.20}{header}{Key ID}
  \omiawirefield{\wireL}{\wireR}{-1.20}{-1.60}{header}{Message ID}
  \omiawirefield{\wireL}{\wireR}{-1.60}{-2.40}{encrypted}{Ciphertext}
  \omiawirefield{\wireL}{\wireR}{-2.40}{-2.80}{field}{Authentication tag}

  \node[bytes,anchor=east] at (\wireL,-.20) {1\,B};
  \node[bytes,anchor=east] at (\wireL,-.60) {1\,B};
  \node[bytes,anchor=east] at (\wireL,-1.00) {4\,B};
  \node[bytes,anchor=east] at (\wireL,-1.40) {8\,B};
  \node[bytes,anchor=east] at (\wireL,-2.00) {Var.};
  \node[bytes,anchor=east] at (\wireL,-2.60) {16\,B};

  \omiawirefield{\plainL}{\plainR}{0}{-.48}{field}{History offset}
  \omiawirefield{\plainL}{\plainR}{-.48}{-.96}{field}{Ephemeral secret}
  \omiawirefield{\plainL}{\plainR}{-.96}{-1.44}{field}{Encoded history}
  \node[bytes,anchor=west] at (\plainR,-.24) {4\,B};
  \node[bytes,anchor=west] at (\plainR,-.72) {32\,B};
  \node[bytes,anchor=west] at (\plainR,-1.20) {Var.};

  \omiawirefield{\plainL}{\plainR}{-2.54}{-3.26}{field}{Application data}
  \node[bytes,anchor=west] at (\plainR,-2.90) {Var.};

  \path[header] (0,-3.47) rectangle (.38,-3.73);
  \node[anchor=west,inner sep=3pt] at (.38,-3.60) {AEAD associated data};
  \path[encrypted] (3.7,-3.47) rectangle (4.08,-3.73);
  \node[anchor=west,inner sep=3pt] at (4.08,-3.60) {AEAD-encrypted};
\end{tikzpicture}%
\endgroup

%% file: sections/discussion.tex
\section{Discussion}\label{sec:discussion}

\subsection{Limitations}

\subsubsection{Fully Active Adversaries}
\label{sec:disc:assumption}

In both our formal analyses of correctness (\cref{sec:correctness}) and security (\cref{sec:security-analysis}), we (implicitly) assume that at least some messages arrive at either peer.
We only formalize correctness with respect to messages that have arrived and assume hidden delivery in our security analysis.
This opens the question whether and how a fully active network adversary could interfere with \protocolname{}, for example, by preventing unobserved key updates from being incorporated into the key derivation.
Below, we examine what such an active network adversary could do, and thus how our assumptions match practice.

\paragraph{Communication disruption.}
Most trivially, a fully active network adversary could simply stop all communication between the two peers. Such a disruption, though, would be detectable by the endpoints, who would then stop communication, which in turn conflicts with the adversary's goal of continuously monitoring traffic.

\paragraph{State divergence.}
An adversary who knows the current keys may inject or modify messages to cause the endpoints' key states to diverge.
Unlike communication disruption, state divergence can persist even after the adversary ceases active interference, preventing endpoints from processing subsequent honestly delivered messages.
Delivery fairness alone is, therefore, insufficient to guarantee consistency and eventual inclusion against active adversaries.

Nevertheless, state-divergence attacks impose substantial operational burdens on adversaries seeking covert interception without disrupting communication.
Although inducing state divergence may require only temporary interference, concealing the resulting inconsistencies while keeping the session alive requires sustained interception and manipulation across all transmission paths.
As endpoints switch forwarding paths, honestly delivered messages expose these inconsistencies.

\paragraph{Potential mitigation.}
Endpoints can mitigate state-divergence attacks by exploiting the fact that an unobserved delivery already establishes a shared secret between them, even prior to acknowledgment.
Concretely, the receiver can use the newly received secret to authenticate its feedback messages independently of the current key-chain state.
Although the sender does not know which previously generated secret arrived, it can verify the authenticator against its bounded set of retained secrets.
This creates an asymmetry between honest endpoints and the adversary: the sender searches only over a small set of retained secrets, whereas the adversary must forge an authenticator without knowing the secret.
We leave the formal design and analysis of this mitigation to future work.

\subsubsection{Directional Keys}
In \protocolname, a single missed key update strengthens the secret key in only one direction: either $A \rightarrow B$ or $B \rightarrow A$, depending on the direction of the unobserved message.
Endpoints can construct a bidirectional shared key by combining the sending keys of both peers; for example, deriving a shared key for epoch $t$ from both $A$'s and $B$'s sending keys at epoch $t$.
Because of out-of-order delivery, endpoints must retain this shared key over a bounded time window.
We leave the exact protocol design and security analysis of bidirectional key derivation to future work.

\subsection{Conditions for an Unobserved Update}
Determining with certainty whether an adversary missed a specific packet is inherently difficult.
Our goal is not to eliminate powerful adversaries entirely, but rather to substantially increase the operational complexity of covert interception.
Reasoning formally about the probability of an unobserved update requires explicit assumptions about both the network (such as path diversity) and the adversary (such as path coverage).
Alternatively, endpoints could achieve unobserved updates through other mechanisms, including anonymous communication networks, diverse trust models, or physical-layer properties.
We leave the exploration of these complementary mechanisms to future work.

%% file: sections/conclusion.tex
\section{Conclusion}

Relying exclusively on public-key cryptography exposes modern Internet communication to a single class of security assumptions, leaving long-lived sessions vulnerable to advances in cryptanalysis, quantum computing, and compromised trust.
In this paper, we demonstrated how to hedge against these risks by pairing existing protocols with \protocolname, an asynchronous, symmetric-only continuous key agreement protocol resilient to arbitrary packet loss.

Two central insights emerge from our work.
First, relaxing the information-theoretic secrecy goal of prior multipath secret-sharing schemes to computational secrecy using symmetric primitives enables high-speed, lightweight continuous key agreement.
By exchanging fresh secrets at high frequency with minimal overhead, endpoints substantially increase the operational difficulty of eavesdropping.
Second, incorporating the temporal dimension removes the need to rely exclusively on spatial path diversity.
Even when an adversary controls vantage points across all forwarding paths, combining multipath transmission with continuous key updates forces continuous, lossless interception across both space and time, because a single missed update suffices to restore secrecy and authenticity.

As multipath transport protocols and next-generation Internet architectures mature, pairing path diversity with high-speed symmetric continuous key agreement provides a practical foundation for assumption-level cryptographic agility.
Looking ahead, integrating \protocolname into production protocols such as TLS and WireGuard, extending the design to bidirectional shared keys, and formalizing mitigations against persistent state-divergence attacks represent promising directions for future work.